%% file: master.tex
\documentclass[lettersize,journal]{IEEEtran}
\usepackage[switch]{lineno}
\usepackage{orcidlink}
\usepackage{amsmath,amsfonts,amsthm,amssymb}
\usepackage{algorithmic}
\usepackage{algorithm}
\usepackage{array}
\usepackage{booktabs}
\usepackage[caption=false,font=footnotesize,labelfont=sf,textfont=sf]{subfig}
\usepackage{textcomp}
\usepackage{stfloats}
\usepackage{url}
\usepackage{verbatim}
\usepackage{graphicx}
\usepackage{tabularx}
\usepackage{cite}
\usepackage{xcolor}

\newtheorem{theorem}{Theorem}[section]

\newtheorem{lemma}[theorem]{Lemma}
\newtheorem*{remark}{Remark}
\newtheorem{definition}{Definition}

\input{macros}

\begin{document}

\author{Samuel Williams, Jyotirmoy Deshmukh
\thanks{S. Williams and J. Deshmukh are with the Department of Computer Science at the University of Southern California, Los Angeles CA. (e-mail: samwilliams@usc.edu, jyotirmoy.deshmukh@usc.edu) This work was supported by the National Science Foundation under Grant IIS-SLES-2417075, a grant from Lockheed Martin Advanced Technology Laboratories, and a grant from Toyota R\&D under the USC Center for Autonomy and AI. 

Digital Object Identifier 10.1109/TCAD.2026.3727395
}
}

\title{Robust Spline-based Planning for Signal Temporal Logic}

\markboth{}%
{S. Williams and J. Deshmukh: Robust Spline-based Planning for Signal Temporal Logic}


\IEEEoverridecommandlockouts
\IEEEpubid{\begin{tabular}[t]{@{}c@{}}
\copyright 2026 IEEE.
Personal use of this material is permitted. Permission from IEEE must be obtained for all other uses, in any current or future media, \\including reprinting/republishing this material for advertising or promotional purposes, creating new collective works, for resale or redistribution to \\servers or lists, or reuse of any copyrighted component of this work in other works.
\end{tabular}}



\maketitle

\begin{abstract}  
  Autonomous systems frequently operate with complex spatial and temporal requirements. They must navigate through constrained environments, complete tasks with deadlines, and respect safety margins. These requirements are naturally captured by formal languages such as Signal Temporal Logic (STL), but bridging the gap between these high-level specifications and low-level dynamically feasible trajectories remains a challenging problem. We present a method to solve for Bézier spline trajectories that robustly satisfy such STL specifications. Bézier splines can be made arbitrarily smooth and enable continuous time satisfaction of these formal specifications when paired with a trajectory tracking controller with bounded tracking error. To expand on the expressiveness of STL specifications, we incorporate derivative predicates, allowing complex constraints to be imposed not only on the position of the system but also on higher-order derivatives. We further investigate the benefits and challenges of planning with non-uniform splines. For uniform splines, our approach formulates a mixed-integer linear program (MILP) or a mixed-integer convex program (MICP). For non-uniform splines, we present two alternative encodings: a mixed-integer bilinear program and a non-convex mixed integer quadratically-constrained program (MIQCP). We characterize the tradeoffs between each of these formulations through extensive simulation across a wide range of spline parameters. Finally, we demonstrate the practical effectiveness of our approach by generating reference trajectories for a quadrotor system, achieving superior tracking performance compared with existing spline-based planning methods. Implementation is available at https://github.com/sjwil/stlbezier.
\end{abstract}


\section{Introduction} 
\IEEEPARstart{T}{emporal} logics such as Linear Temporal Logic (LTL) \cite{baier_principles_2008} and Signal Temporal Logic (STL) \cite{maler_monitoring_2004} are popular formalisms to express desired behaviors of a system. The control synthesis \cite{kress-gazit_synthesis_2018,belta_formal_2019} problem is to generate a controller that is guaranteed to steer the system trajectories to satisfy a given specification. Control synthesis has received much attention and can be broadly classified into automata-theoretic methods and optimization-based methods. 
Automata-theoretic methods \cite{kress-gazit_temporal-logic-based_2009,tumova_receding_2014,guo_multi-agent_2015,schillinger_simultaneous_2018,camacho_finite_2018,kloetzer_ltl_2006,ulusoy_optimal_2011,kurtz_temporal_2023,williams_automatic_2025} use a discrete model of the system (as a finite labeled transition system) and compute plans by searching for accepting paths of the model composed with the specification. Once an accepting plan is found, the discrete satisfying path needs to be translated into a continuous path in the state space of the system which can be done though sampling-based motion planning \cite{bhatia_sampling-based_2010,karaman_sampling-based_2009,mcmahon_sampling-based_2014,vasile_sampling-based_2013}, spline interpolation \cite{kurtz_temporal_2023,williams_automatic_2025}, or by directly synthesizing an abstract controller with abstraction-based controller design \cite{tabuada_verification_2009,rungger_scots_2016,majumdar_abstraction-based_2020}. While these approaches have seen wide usage, the system models are often extremely large due to the discretization of the continuous state space, and the automaton used to represent LTL specifications grows exponentially with the size of the specifications \cite{baier_principles_2008}. 

Optimization-based methods \cite{belta_formal_2019} formulate the satisfaction of a temporal logic objective as an optimization problem. One class of optimization-based methods discretize the trajectory with a fixed time step and use a mixed-integer linear program or mixed-integer convex program (MILP/MICP) to encode satisfaction of the given LTL or STL specification \cite{karaman_optimal_2008,raman_model_2014,sadraddini_robust_2015,farahani_robust_2015}. System dynamics are explicitly incorporated in the constraints of the problem and
hence must be linear or linearized. The number of binary variables in the resulting
MILP/MICP grows linearly with the size of the given specification and the planning horizon; solving the resulting MILP/MICP is itself exponential in the number of binary variables. Using too few time steps can lead to clipping and pass-through problems where the discrete path satisfies the specification, but the continuous path intersects with obstacles or otherwise violates the specification. Problems with long horizons and large specifications are therefore practically challenging to solve. Another approach is to directly optimize the temporal logic robustness \cite{donze_robust_2010,fainekos_robustness_2009} using the gradient \cite{leung_backpropagation_2023} or smoothed-gradient \cite{pant_smooth_2017,pant_fly-by-logic_2018,gilpin_smooth_2021,hashemi_lb4tl_2024}. The non-convexity of the robustness means these methods may get stuck in local optima whereas MILP/MICP-based methods can guarantee global optimality. Control barrier functions (CBF) \cite{lindemann_control_2019,lindemann_decentralized_2019} guarantee continuous time satisfaction with a controller that can be solved with convex programming, however this method relies on expert knowledge to design appropriate CBFs for each formula and only applies to a limited fragment of STL. \IEEEpubidadjcol

\begin{figure}[tb]
    \centering
    \subfloat[\doorpuzzle-A: piecewise linear. ]{\includegraphics[width=0.8\columnwidth]{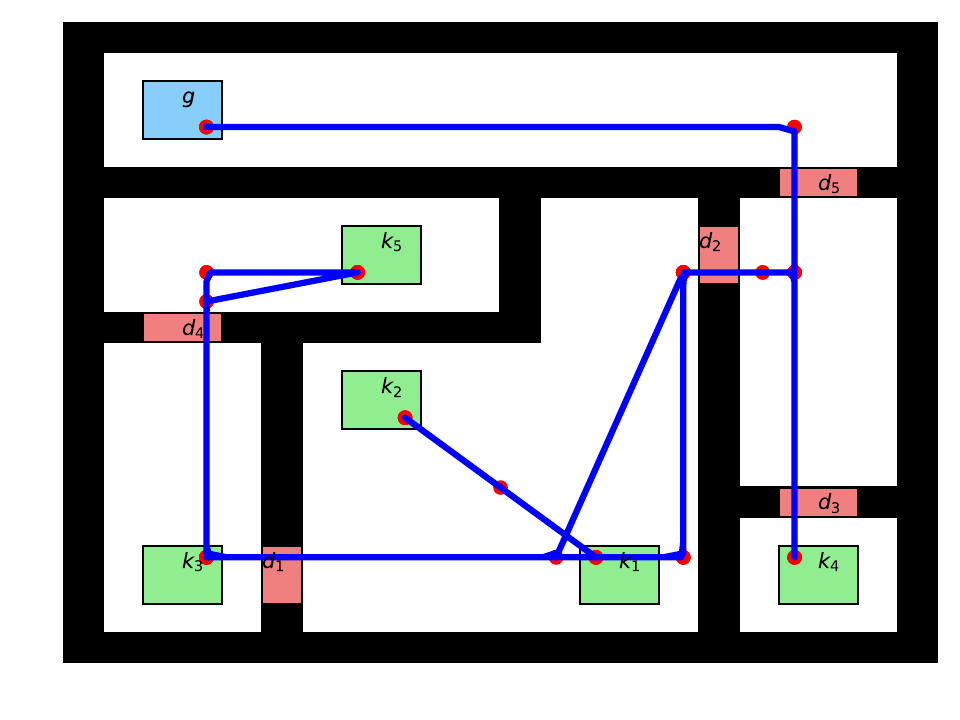}} \\ 
    \subfloat[\doorpuzzle-B: $C^2$ spline.]{\includegraphics[width=0.8\columnwidth]{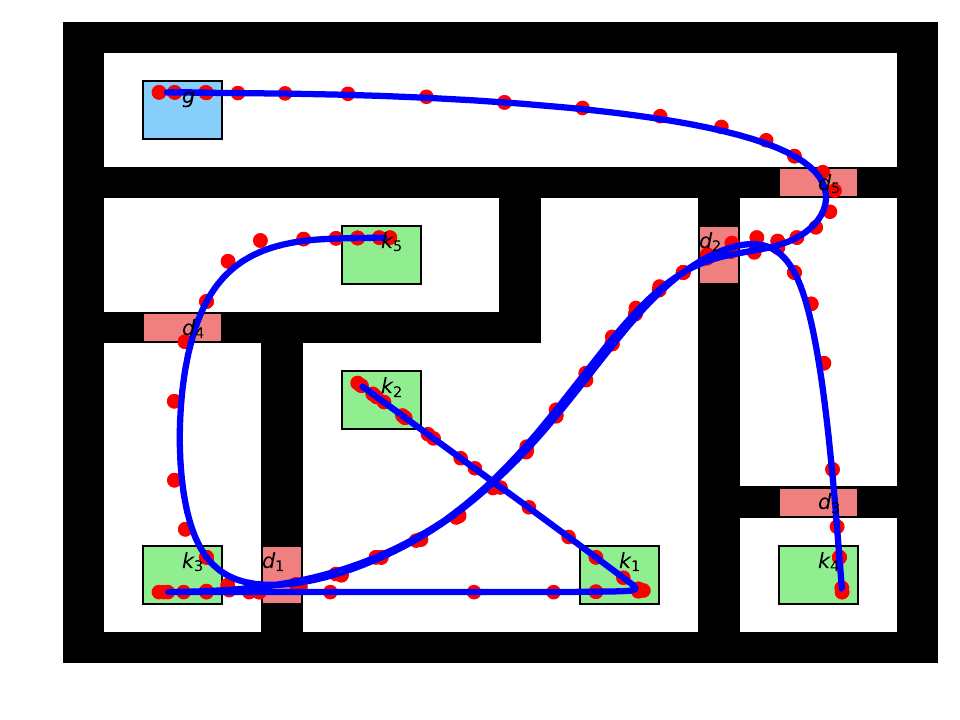}}
    \caption{Solutions of various spline degree $k$ of the \doorpuzzle\;benchmark. Control points are marked with the red dots and the line displays the spline trajectory over time. Setting $k=1$ results in piecewise linear paths. Increasing the degree allows for paths of arbitrary smoothness which are easier for trajectory tracking controllers to follow.}
    \label{fig:door_puzzle}
\end{figure}

In \cite{sun_multi-agent_2022}, the authors construct a MILP to solve for piecewise linear (PWL) paths for a multi-agent system to satisfy a multi-agent STL specification. In this paper, we substantially generalize their formulation from PWL paths to {\em B\'ezier splines}. Although this generalization introduces additional variables to the problem, B\'ezier splines have two major advantages. They enable solved paths to be $d$-times continuously differentiable ($C^d$), for any desired $d \in \mathbb{N}$ and enable specifications on the time derivatives of the path. Figure~\ref{fig:door_puzzle} displays an example PWL path and a $C^2$ B\'ezier spline that must pick up several keys before passing through their associated doors in order to reach a final goal. Depending on the dynamics of the robot, planning a smooth path can be more desirable as they are easier for trajectory tracking controllers for non-holonomic systems to follow. Tracking controllers often undershoot or overshoot PWL paths as they have discontinuous velocity.

For the class of differentially flat systems, spline trajectories can be designed to be dynamically feasible. By leveraging the properties of B\'ezier splines, our method guarantees {\em continuous-time} and {\em robust} satisfaction of the specification. This eliminates the clipping and pass-through challenges that arise from discretizations, and guarantees that any executed trajectory of a system under bounded error will also satisfy the specification. We also expand on related work that synthesizes B\'ezier splines to satisfy LTL specifications \cite{kurtz_temporal_2023,williams_automatic_2025} by exploring the computational challenges and possible benefits of non-uniform splines, or splines with varying time durations per segment. Non-uniform splines can improve solution quality relative to uniform splines, but introduce bilinear constraints into the optimization problem. We examine two methods for encoding non-uniform time, a {\em continuous} encoding that treats the time duration for each segment as a bounded continuous variable, and a {\em discrete} encoding that chooses time durations from a small discrete set. We evaluate our proposed method on several benchmark scenarios with a broad range of spline parameters to present a comprehensive picture of the benefits and drawbacks of different parameter choices. 

To summarize, our main contributions are:
\begin{enumerate}
    \item We introduce a MILP/MICP that solves for the control points of a $C^d$ B\'ezier spline that is $\epsilon$-robust for an STL formula in {\em continuous time}. This guarantees a trajectory tracking controller with bounded error will also satisfy the formula. 
    \item We incorporate derivative predicates that enable specifications on arbitrary time derivatives of the spline. This allows for easier encoding of constraints on velocities, accelerations, and higher-order derivatives. 
    \item We introduce a mixed-integer bilinear program or non-convex MIQCP that solves for the control points of a $C^d$ non-uniform B\'ezier spline that is $\epsilon$-robust for an STL formula. 
    \item We demonstrate our method on multiple benchmarks with a variety of spline parameters, and experimentally test a trajectory tracking controller for a quadrotor system against the trajectories planned by related methods \cite{sun_multi-agent_2022,pant_fly-by-logic_2018}.
\end{enumerate}

\section{Preliminaries}
Let $\mathbb{R}$ and $\mathbb{N}$ be the set of real numbers and natural numbers respectively. Let $B_{\epsilon}(x) := \{y \in \mathbb{R}^n \mid \|y-x\|_2 \leq \epsilon\}$ be the $\epsilon$-ball centered at $x$ for $\epsilon > 0$. For a matrix $A \in \mathbb{R}^{m \times n}$ and vector $b \in \mathbb{R}^m$, let $\poly(A, b) := \{x \in \domain \mid Ax \leq b\}$ be a convex polytope in $\mathbb{R}^n$ with $m$ faces and let $A^{(o)}$ denote the $o$-th row of $A$ and let $b^{(o)}$ denote the $o$-th element of $b$. A {\em time domain} $\Time$ is a finite or infinite set $\Time \subseteq \mathbb{R}^{\geq 0}$ with $0 \in \Time$. An $\domain$-valued {\em signal} $\signal$ is a function $\signal \colon \Time \to \domain$. A signal is $C^d$ for $d \in \mathbb{N}$ iff it is continuous and its first $d$ derivatives $\diff[d]{\signal}{t}$ are continuous.   

\subsection{B\'ezier Splines}

A {\em spline} is a piecewise curve which can be used to interpolate a sequence of points in $\domain$ \cite{knott_interpolating_2000}. Splines are defined by the time concatenation of a sequence of parametric curves, called {\em spline segments}. Segments are determined from a sequence of points $p_0, \hdots, p_k$. Each $p_i \in \domain$ for $i \in \{0, \hdots, k\}$ is called a {\em control point}. B\'ezier splines \cite{piegl_NURBS_1997,prautzsch_bezier_2002} are a specific kind of spline that is extensively used in the motion planning literature (e.g.  \cite{lau_kinodynamic_2009,tordesillas_faster_2019,tordesillas_mader_2022,zhou_robust_2019,preiss_trajectory_2017}). 
\begin{figure}[tb]
    \centering
    \includegraphics[width=0.5\linewidth]{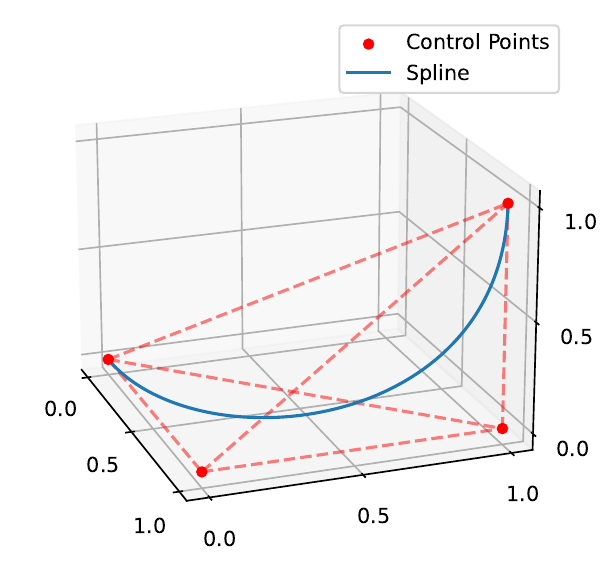}
    \caption{Example cubic B\'ezier curve. The curve remains within the convex hull of the control points. }
    \label{fig:spline}
\end{figure}
Each B\'ezier spline segment is a polynomial function of degree $k \in \mathbb{N}$, defined using the Bernstein basis polynomials. For spline degree $k$, there are $k + 1$ Bernstein basis polynomials. 
\begin{definition}[Bernstein Basis Polynomial] For $i \in \{0, \hdots, k\}$, the Bernstein basis polynomial $B_{i, k}\colon [0, \tdelta] \rightarrow \mathbb{R}$ is defined by:
\begin{equation}
B_{i,k}(t) = \binom{k}{i}\left(1 - \frac{t}{\tdelta}\right)^{k - i}\left(\frac{t}{\tdelta}\right)^i
\end{equation}
\end{definition}
Where $\tdelta > 0$ is a strictly positive real number representing the time duration of the segment. Often $\tdelta = 1$ but we allow the parameter to be a design choice to enable greater flexibility on the timing of planned curves.
We later refer to the following properties of Bernstein basis polynomials:
\begin{subequations}
\begin{align}
     \sum_{i = 0}^k B_{i,k}(t) &= 1 \label{eq:bern_convex}\\
     B_{i,k}(t) &\geq 0 ,\text{ for } t \in [0, \tdelta] \label{eq:bern_convex_2}\\
     B_{i,k}(t) &> 0  ,\text{ for } t \in (0, \tdelta) \label{eq:bern_g_0} \\
    B_{i,k}(0) &= \delta_{i,0} \label{eq:delta_start}\\ 
    B_{i,k}(\tdelta) &= \delta_{i,k} \label{eq:delta_end} \\
    \diff{B(t)_{i,k}}{t} &= \frac{k}{\tdelta}(B_{i-1,k-1}(t) - B_{i,k-1}(t))\label{eq:bernstein_derivative}
\end{align}
\end{subequations}
Here, $\delta_{i,j}$ is the Kronecker delta function i.e. $\delta_{i, j} = 1$ if $i = j$ and $0$ otherwise. A B\'ezier curve is defined using the Bernstein basis polynomials as the coefficients of a convex combination of $k+1$ chosen control points $p_i \in \domain$ for $i = \{0, \hdots, k\}$.
\begin{definition}[B\'ezier Curve]\label{def:curve}
    A B\'ezier curve $b\colon [0, \tdelta] \rightarrow \mathbb{R}^n$ is defined as
\begin{equation}
    b(t) := \sum_{i = 0}^k B_{i,k}(t) p_i
\end{equation}
\end{definition}
An example cubic B\'ezier curve is displayed in Figure~\ref{fig:spline}. The following useful properties immediately follow from (\ref{eq:bern_convex}-\ref{eq:bernstein_derivative}):
\begin{enumerate}
\item[a.] The curve interpolates the first and last points $b(0) = p_0$ and $b(\tdelta) = p_k$. 
\item[b.] The derivative of a B\'ezier curve is another B\'ezier curve of degree $k - 1$. 
\item[c.] The curve is bounded by the convex hull of the control points.
\end{enumerate}
Applying (\ref{eq:bernstein_derivative}) yields an expression for the derivative of a B\'ezier curve. 

\begin{lemma}\label{lemma:bezier_single_derivative}The derivative of a B\'ezier curve with control points $(p_0, \hdots, p_k)$ is a B\'ezier curve of degree $k - 1$ with control points $(\frac{k}{\tdelta}(p_1 - p_0), \hdots, \frac{k}{\tdelta}(p_k - p_{k - 1}))$ 
\begin{equation} \label{eq:bezier_single_derivative}
    \curvederivative{t} := \sum_{i = 0}^{k - 1}B_{i, k-1}(t)  \frac{k}{\tdelta} (p_{i + 1} - p_i)
\end{equation}
\end{lemma}
Applying Lemma \ref{lemma:bezier_single_derivative} recursively yields an expression for the $d$-th derivative of a B\'ezier curve. 
\begin{lemma}\label{lemma:bezier_derivative} The $d$-th derivative of a B\'ezier curve is given by
\begin{equation}
    \curvederivativeargs{t}{}{d} := \sum_{i = 0}^{k - d}B_{i, k-d}(t)\frac{k!}{(\tdelta)^d(k-d)!}\sum_{\nu = 0}^{d}\binom{d}{\nu}(-1)^{\nu + d}p_{i+\nu}
\end{equation}
\end{lemma}

A B\'ezier spline $\spline = (b^1, \hdots, b^l)$ is constructed by concatenating $l$ B\'ezier curves in time. Let $p := (p^1, \hdots, p^l)$ be the control points of the spline where each $p^j = (p^j_0, \hdots, p^j_k)$ is the sequence of control points of the $j$-th segment. Let $t_1, \hdots, t_l$ be the sequence of start times for each segment, and let $t_{l+1}$ be the end time for the $l$-th segment. Let $\tdelta_j = t_{j+1} - t_j$ refer to the time duration of segment $j \in \{1, \hdots, l\}$. The spline is called {\em uniform} if all curves share the same value of $\tdelta$, i.e. $\tdelta_j = \tdelta_{j'}$ for $j,j' \in \{1, \hdots, l\}$ and {\em non-uniform} otherwise. The value of the spline at time $t$ is found by querying the $\argmax_j t_j \leq t$ segment at time $t - t_j$. As each B\'ezier curve is a polynomial function, constraints that ensure the spline is $C^d$, or $d$-times continuously differentiable, are encoded by checking equivalence of the first $d$ derivatives of neighboring spline segments at each $t_j$. It follows immediately from Lemma \ref{lemma:bezier_derivative} these constraints are linear as the control points of the $d$-th derivative are a linear function of the control points of the curve. If the spline is non-uniform, these constraints are instead bilinear as the $(\tdelta_j)^d$ expression is multiplied by the control points. Note for splines of degree $k = 1$, Definition \ref{def:curve} reduces to a linear interpolation between two points. Hence, B\'ezier splines generalize piecewise-linear paths. 

\subsection{Signal Temporal Logic}
Signal Temporal Logic \cite{maler_monitoring_2004} is a formal language used to specify acceptable properties of real-time systems. A {\em predicate function} $f$ is a function $f\colon \domain \to \mathbb{R}^m$, a {\em signal predicate} $\predicate$ is a Boolean function $\predicate\colon x \mapsto f(x) \geq 0$ that records whether $f$ is nonnegative on $x \in \domain$. 
For $C^d$ signals we additionally define the {\em derivative predicate} $\dpredicate $ which uses a predicate function $f$ and records whether $f$ is nonnegative on the $d$-th derivative of $x$. 
In this paper, we assume all signal predicates are defined by convex polytopes i.e. $f(x) = b - Ax$ where $A \in \mathbb{R}^{m\times n}$ and $b \in \mathbb{R}^m$. 

The syntax of an STL formula in negation normal form is defined as follows 
\begin{multline}
    \formula ::= \predicate \OR \neg \predicate \OR \dpredicate \OR \neg \dpredicate \OR \formula_1 \land \formula_2 \OR \formula_1 \lor \formula_2 \\ \OR \STLf{[a, b]}\formula \OR \STLg{[a, b]} \formula \OR \formula_1 \STLu{[a, b]} \formula_2 \OR \formula_1 \STLr{[a, b]} \formula_2
\end{multline}
where $\formula, \formula_1, \formula_2$ are STL formulas and $a, b \in \mathbb{R}^{\geq 0}$ denote the lower and upper bounds for a time interval. We assume intervals are well-formed, i.e. $b > a$. The Boolean semantics of an STL formula are defined using a signal $\signal$ and time $t \in \mathbb{R}^{\geq 0}$
where $(\signal, t) \vDash \formula$ denotes $\signal$ ``satisfies'' $\formula$ at time $t$. The full semantics are presented in the appendix. The horizon of an STL formula $\formula$ is defined as the minimum time window required to decide whether $\signal \vDash \formula$ \cite{dokhanchi_-line_2014}, and is denoted by $hrz(\formula)$.

\subsection{Robust Satisfaction}
The robustness degree \cite{fainekos_robustness_2009} of an STL formula specifies a bound on the maximum perturbation of the signal which guarantees any signal within that perturbation shares the same Boolean truth value with respect to the formula. One can define quantitative semantics for STL \cite{donze_robust_2010} which under-approximate the robustness degree, but are simpler to compute and can be used as a metric to directly optimize the signal to robustly satisfy the formula. In this paper, we use the convex-hull property of B\'ezier splines to under-approximate the robustness degree. As we use derivative predicates, we consider a definition of the robustness degree that incorporates the signal derivatives. 
\begin{definition}[$\epsilon$-Robust]
    Let $\signal \vDash \formula$ be a $C^d$ signal where $\formula$ contains derivative predicates up to degree $d$. 
    The signal $\signal$ is $\epsilon$-robust for $\epsilon > 0$ if for all $C^d$ signals $\signal'$ where 
    \begin{equation}
        \sup_{d' \in \{0, \hdots, d\}, 
        t \in [0, hrz(\formula)]} \left\|\diff[d']{\signal'(t)}{t} - \diff[d']{\signal(t)}{t}\right\|_2 \leq \epsilon \Rightarrow \signal' \vDash \formula.
    \end{equation}
\end{definition}
This definition implies that any $C^d$ signal that differs from $\signal$ by at most $\epsilon$ in both the function value and each of the first $d$ derivatives also satisfies the specification. Note if $\formula$ only contains derivative predicates up to degree $d' < d$, only the first $d'$ derivatives need to satisfy the condition for $\signal$ to be $\epsilon$-robust as a $C^d$ signal is also a $C^{d'}$ signal. In practice, we interpret signals $\signal$ as nominal trajectories planned to satisfy the system's specification $\formula$. However, due to model uncertainty, disturbances, state estimation errors, and tracking error, a trajectory tracking controller may accumulate enough error that the actual trajectory of the system now violates $\formula$. This is especially likely when small deviations from the signal $\signal$ do not satisfy $\formula$, i.e. when $\epsilon$ is small. To mitigate this issue and guarantee satisfaction for trajectory tracking controllers with bounded error, planning $\epsilon$-robust signals is desirable. 

\subsection{Problem Definition}

In this paper, we present a method to solve for a $C^d$ B\'ezier spline $\spline$ that defines a $\mathbb{R}^n$-valued continuous-time signal $\spline(t)$ that is $\epsilon$-robust for $\formula$ for chosen $\epsilon > 0$ and $d \in \mathbb{N}$. We minimize a convex cost function $J\colon \mathbb{R}^{lkn} \to \mathbb{R}$ on the control points of the spline.
\begin{subequations} \label{eq:problem_def}
\begin{align} 
    \min_p \qquad& J(p) \\ 
    \text{s.t.} \quad& \spline \in C^d \\
    & \spline \text{ is } \epsilon\text{-robust for} \formula
\end{align}
\end{subequations}
Additionally, we analyze the impact of user-specified parameters, e.g. robustness $\epsilon$, spline segments $l$, spline order $k$, and the degree of continuous differentiability $d$, along with uniform and non-uniform spline encodings.

\section{Solving for a B\'ezier Spline with a MILP}

In this Section, we present our main results on formulating (\ref{eq:problem_def}) as a variety of constrained optimization problems which can be solved with an off-the-shelf solver. For the case of uniform splines and linear (resp. convex quadratic) cost functions, we show the above problem can be encoded as an MILP (resp. MICP). For non-uniform splines, we present mixed integer bilinear program and non-convex MIQCP formulations that achieve lower cost than the associated uniform examples but incur a computational penalty. 

\subsection{Encoding constraints for robust satisfaction} \label{sec:encoding}
We inductively define linear constraints on the control points of a spline that encodes the $\epsilon$-robust satisfaction for any STL formula $\formula$. By leveraging the convex-hull property of B\'ezier splines, we extend the approach presented by Sun et al. \cite{sun_multi-agent_2022} from PWL trajectories to splines of arbitrary degree. 

We introduce a Boolean variable $z_j^{\formula}$ for $j \in \{1, \hdots, l\}$ which denotes whether the spline starting at $t_j$ (or the $j$-th segment) $\epsilon$-robustly satisfies $\formula$. Of course, we want to ensure that $z_1^{\formula} = \top$ and we define constraints on each variable inductively. Recall that signal predicates $\formula = \predicate$ and their negation $\formula = \neg \predicate$ are defined using a convex polytope $\poly(A, b)$. Construct $z_j^{\formula}$ by bloating or shrinking $\poly(A, b)$ such that any bounded perturbation of the control points of the segment shares the same truth value of the predicate. 
\begin{align}
    z_j^{\predicate} &= \bigwedge_{o=1}^m \bigwedge_{i = 0}^k(b^{(o)}-A^{(o)}\cdot p_i^j - \epsilon\|A^{(o)}\|_2 \geq 0) \label{eq:lcf_ap}\\
    z_j^{\neg \predicate} &= \bigvee_{o=1}^m \bigwedge_{i = 0}^k(A^{(o)}\cdot p_i^j - b^{(o)} - \epsilon\|A^{(o)}\|_2 \geq 0) \label{eq:lcf_negap}
\end{align}

Intuitively, the term $\epsilon\|A^{(o)}\|_2$ scales the $o$-th face of the polytope in or out $\epsilon$ along its normal vector. Equation (\ref{eq:lcf_ap}) requires each control point of the $j$-th segment to be within the shrunken polytope, while (\ref{eq:lcf_negap}) requires there to exist at least one face of the bloated polytope where each control point of the $j$-th segment is outside of.  These conditions are sufficient for the entire $j$-th segment of the B\'ezier spline to be inside the shrunken (resp. outside the bloated) polytope for a signal predicate (resp. negated signal predicate).\footnote{If $k =1$, the B\'ezier spline defines a piecewise linear path and the above constraints reduce to those presented in \cite{sun_multi-agent_2022}}. 
\begin{lemma}\label{lemma:ap}
    Given a B\'ezier segment $b^j$ defined by control points $(p^j_0, \hdots, p^j_k)$ and an atomic predicate $\predicate$ defined by linear predicate function $f(x) = b - Ax$, if $z_j^{\predicate} = \top$, then for all $t \in [t_j, t_{j+1}]$ we have $B_{\epsilon}(b^j(t)) \subseteq \poly(A, b)$.
\end{lemma}
\begin{proof}
    Consider the polytope $P:= \{x \in \domain \OR \bigwedge_{o=0}^m (b^{(o)}-A^{(o)}\cdot x - \epsilon\|A^{(o)}\|_2 \geq 0)\}$ which is obtained by shrinking each face of $\poly(A, b)$ by $\epsilon$ along their normal vector. By (\ref{eq:lcf_ap}), $p_i^j$ is chosen to be within $P$. By (\ref{eq:bern_convex}-\ref{eq:bern_convex_2}), the value of the segment $b^j(t)$ for $t \in [t_j, t_{j + 1}]$ is a convex combination of the control points and therefore contained within $P$ as $P$ is convex. It follows that $B_{\epsilon}(b^j(t)) \subseteq \poly(A, b)$ for all $t \in [t_j, t_{j+1}]$. 
\end{proof}
\begin{lemma}\label{lemma:negap}
    Given a B\'ezier segment $b^j$ defined by control points $(p^j_0, \hdots, p^j_k)$ and an atomic predicate $\predicate$ defined by linear predicate function $f(x) = b - Ax$, if $z_j^{\neg\predicate} = \top$, then for all $t \in [t_j, t_{j+1}]$ we have $B_{\epsilon}(b^j(t)) \cap \poly(A, b) = \emptyset$.
\end{lemma}
\begin{proof}
    There exists $o \in \{1, \hdots, m\}$ where for each $p^j_i$ for $i \in \{0, \hdots, k\}$ we have $b^{(o)}-A^{(o)}\cdot p_i^j - \epsilon\|A^{(o)}\|_2 \geq 0$. In other words, each control point is within the half-space $P := \{x \in \domain \OR b^{(o)}-A^{(o)}\cdot x - \epsilon\|A^{(o)}\|_2 \geq 0\}$. By (\ref{eq:bern_convex}-\ref{eq:bern_convex_2}), the value of the segment $b^j(t)$ for $t \in [t_j, t_{j + 1}]$ is a convex combination of the control points and therefore also contained within this half-space. As $P$ was obtained by moving a face of $\poly(A, b)$ by $\epsilon$ along it's outward facing normal vector, each point within this half-space is at least $\epsilon$ away from $\poly(A, b)$. Therefore, for all $t \in [t_j, t_{j + 1}]$ we have $B_{\epsilon}(b^j(t)) \cap \poly(A, b) = \emptyset$.
\end{proof}
\begin{remark}
    The proofs of Lemmas~\ref{lemma:ap} and \ref{lemma:negap} requires each spline segment to be contained within the convex hull of the control points. Other choices of splines such as B-splines, NURBS \cite{piegl_NURBS_1997}, or the MINVO basis \cite{tordesillas_minvo_2022} share similar properties so constraints (\ref{eq:lcf_ap}-\ref{eq:lcf_negap}) can be easily extended to apply to these representations. However, the convex hull of a B-spline or NURBS curve is typically more conservative than an equivalent B\'ezier spline, which can result in more conservative trajectories and additional segments or control points necessary for a feasible solution. As any two sets of polynomial basis functions of the same degree can be converted into one another via a linear transformation, one could also use a different spline formulation while encoding the $\epsilon$-robust satisfaction of the spline using the method described in this section with the transformed B\'ezier control points. 
\end{remark}
Now, we consider derivative predicates and negated derivative predicates. For the $d$-th derivative, we introduce continuous variables $\Dcontrolpoint{d} \in \domain$ for $i \in \{0, \hdots, k - d\}$ and $j \in \{1, \hdots, l\}$ to denote the $i$-th control point of the $d$-th derivative of the $j$-th spline segment. Recall from Lemma \ref{lemma:bezier_derivative} the control points of the $d$-th derivative of a B\'ezier spline segment $j$ for $i \in \{0, \hdots, k - d\}$ are
\begin{equation}
    \frac{k!}{(\tdelta_j)^d(k-d)!}\sum_{\nu = 0}^{d}\binom{d}{\nu}(-1)^{\nu + d}p^j_{i+\nu}.
\end{equation}
As it simplifies the constraints presented later, we factor out the $\frac{k!}{(\tdelta_j)^d(k-d)!}$ term and constrain the value of $\Dcontrolpoint{d}$ to
\begin{equation} \label{eq:dcontrolpoint}
    \Dcontrolpoint{d} = \sum_{\nu = 0}^{d}\binom{d}{\nu}(-1)^{\nu + d}p^j_{i+\nu}
\end{equation}
which can also be defined recursively as 
\begin{equation}
    \Dcontrolpoint{d} = \Dcontrolpointi{d-1}{i+1} - \Dcontrolpoint{d - 1}.
\end{equation}
As the derivative of a B\'ezier spline is a B\'ezier spline of one less degree and we have already described constraints that ensure a B\'ezier spline segment satisfies a signal predicate or negated signal predicate $\epsilon$-robustly, we can apply the same approach here. We introduce a Boolean variable $z_j^{\formula}$ for $\formula = \dpredicate$ or $\formula = \neg \dpredicate$ and add constraints that bloat or shrink $\poly(A, b)$.
\begin{align}
    z_j^{\dpredicate} &= \bigwedge_{o=1}^m \bigwedge_{i = 0}^k(b^{(o)}-A^{(o)}\cdot \frac{k!\Dcontrolpoint{d}}{(\tdelta_j)^d(k-d)!} - \epsilon\|A^{(o)}\|_2 \geq 0) \label{eq:lcf_dap}\\
    z_j^{\neg \dpredicate} &= \bigvee_{o=1}^m \bigwedge_{i = 0}^k(A^{(o)}\cdot \frac{k!\Dcontrolpoint{d}}{(\tdelta_j)^d(k-d)!} - b^{(o)} - \epsilon\|A^{(o)}\|_2 \geq 0) \label{eq:lcf_negdap}
\end{align}

Once one verifies that each $\frac{k!\Dcontrolpoint{d}}{(\tdelta_j)^d(k-d)!}$ are indeed the control points of the $d$-th derivative, it is straightforward to prove analogous statements to Lemmas \ref{lemma:ap}, \ref{lemma:negap}. See the appendix for the proofs. 
\begin{lemma}\label{lemma:dap}
    Given a B\'ezier segment $b^j$ defined by control points $(p^j_0, \hdots, p^j_k)$ and a derivative predicate $\dpredicate$ defined by linear predicate function $f(x) = b - Ax$, if $z_j^{\dpredicate} = \top$, then for all $t \in [t_j, t_{j+1}]$ we have $B_{\epsilon}\left(\diff[d]{b^j(t)}{t}\right) \subseteq \poly(A, b)$.
\end{lemma}
\begin{lemma}\label{lemma:negdap}
    Given a B\'ezier segment $b^j$ defined by control points $(p^j_0, \hdots, p^j_k)$ and a derivative predicate $\dpredicate$ defined by linear predicate function $f(x) = b - Ax$, if $z_j^{\neg \dpredicate} = \top$, then for all $t \in [t_j, t_{j+1}]$ we have $B_{\epsilon}\left(\diff[d]{b^j(t)}{t}\right) \cap \poly(A, b)  = \emptyset$.
\end{lemma}

Now, we derive a set of linear (resp. bilinear) constraints to ensure the spline is $C^d$ if it is uniform (resp. non-uniform). Due to (\ref{eq:delta_start}-\ref{eq:delta_end}), we set the the first and last control points of adjacent sections to be equal in order for the spline to be continuous. 
\begin{equation}\label{eq:c}
    p^j_k = p^{j+1}_0
\end{equation}
A similar procedure applies for each of the derivatives as the $d$-th derivative is a B\'ezier spline of degree $k-d$. 
\begin{equation}\label{eq:cd}
    \frac{\Dcontrolpointij{d}{k-d}{j}}{(\tdelta_j)^d} = \frac{\Dcontrolpointij{d}{0}{j+1}}{(\tdelta_{j+1})^d}
\end{equation}

The encoding for conjunction, disjunction, and each temporal operator are identical to those introduced in \cite{sun_multi-agent_2022} and presented in the appendix. Any spline that satisfies these constraints will be $C^d$, and if $z_1^{\formula}$ is true, it will be $\epsilon$-robust for $\formula$. The proof of this theorem is presented in the appendix. 
\begin{theorem}\label{thm:soundness}
    Given an STL formula $\formula$, spline length $l$, spline order $k$, and each $z_j^{\formula}$ for $j \in \{1, \hdots, l\}$ constructed using the encoding in this section, any B\'ezier spline $\spline$ with control points $(p_i^j)_{i \in \{0, \hdots, k\}, j \in \{1, \hdots, l\}}$ satisfying the constraints defined in this section is $C^d$. Moreover, if $z_1^{\formula}$ is true, then $\spline$ is $\epsilon$-robust for $\formula$.
\end{theorem}
Finally, we discuss the construction of cost functions $J$. The control points of the spline and of each derivative are useful to define sensible cost functions. While there is no closed form solution for the arc length of a B\'ezier spline, one can approximate it using normed differences of successive control points.
\begin{equation}
    \sum_{j=0}^l\sum_{i=0}^{k}\| p_{i+1}^j - p_i^j\|_2
\end{equation}
Using the $L^1$ norm makes the objective linear. The $L^2$ norm makes the objective a strict over-approximation of the arc length, but is a quadratic objective. Similar terms can be constructed to penalize or constrain velocity, acceleration, and higher order derivatives using the variables defined above. As the control effort for a system is often related to higher-order derivatives, e.g. the acceleration, jerk, or snap, this cost function construction can be used to penalize an approximation of the control effort. We explore this further in Section~\ref{sec:tracking}. 

\subsection{Discrete encoding of non-uniform time} \label{sec:encoding}

For uniform splines, $\tdelta_j$ is constant and constraints (\ref{eq:lcf_dap}-\ref{eq:lcf_negdap}) are therefore linear. For non-uniform splines, each $\tdelta_j$ is a variable of the problem which makes these constraints bilinear. Additionally, constraints (\ref{eq:lcf_dap}-\ref{eq:lcf_negdap}) can cause numerical stability issues for higher order derivatives as the $\frac{k!}{(k-d)!}$ term grows exponentially with the number of derivatives and $\frac{1}{(\tdelta_j)^d}$ can explode or vanish if $\tdelta_j$ is not close to $1$. The most obvious encoding is to introduce a continuous variable for $\tdelta_j$ and for each successive power of $\frac{1}{\tdelta_j}$ with appropriate constraints. We refer to this encoding as the {\em continuous} encoding.  However, this induces a non-convex MIQCP instead of an MILP for the case of uniform splines and linear objectives, which makes the introduction of non-uniformity a significant computational challenge. To this end, we explore an additional encoding that picks each $\tdelta_j$ from a (small) finite set $\timeset$ where $\timeset \subset \mathbb{R}^{> 0}$. We refer to this encoding as the {\em discrete} encoding. This encoding does not change the fact these constraints are bilinear, or that our method guarantees robust satisfaction in continuous time. However, this severely restricts the possible timing values for each segment which provides the solver with a smaller feasible domain. Appropriately designed sets $\timeset$ can therefore strike a balance between solution quality and computational time. 

\subsection{Complexity}
In the uniform case, our method defines a MILP or MICP which are both NP-hard. Without referring to any specific algorithm, the complexity of these programs scale exponentially (in the worst case) with the number of integer and binary variables. We use the big-M method to handle disjunctions which introduces a binary variable for each child of a disjunction. As we introduce a binary variable for each subformula and spline segment, and each subformula in the worst case is encoded as a disjunction over the $l$ segments of the spline, there are $\mathcal{O}(l^2 |\formula|)$ binary variables. Note this is independent from the spline order $k$ and dimension $d$, though the number of continuous variables and constraints of the program do scale linearly with both.

The number of continuous variables needed to represent the spline control points and each of the $d$ derivatives is bounded by $\mathcal{O}(nl(d+1)(k+1))$ as a variable is needed for each dimension of each control point $p_i^j$ for $i \in \{0, \hdots, k\}$, $j \in \{1, \hdots, l\}$ and for each derivative. While additional continuous variables typically have less impact than integer or binary variables in MILP problems, requiring more segments, a higher order spline, or more derivatives does come at a computational cost. 

For non-uniform splines, our method defines a mixed-integer bilinear program or a non-convex MIQCP which are both also NP-hard. Defining each $\tdelta_j$ as a continuous variable introduces no additional binary variables but practically makes the problem harder to solve as it replaces some linear constraints with bilinear ones. The alternative encoding in Section \ref{sec:encoding} can be achieved with a binary variable for each item in $\timeset$ and segment, making the overall number of binary variables $\mathcal{O}(l^2 |\formula| + l|\timeset|)$. 

As the number of binary variables in the worst case scales quadratically with the number of segments, and algorithms scale exponentially with the number of binary variables, long horizon specifications are a significant challenge. However, relative to MILP-based methods that directly solve for control inputs, a spline segment can represent a much longer duration of time which reduces the impact of this problem.

\subsection{Optimality}
Each presented formulation (MILP, MICP, mixed-integer bilinear program, and non-convex MIQCP) can be solved to global optimality using a branch-and-bound algorithm. However, these algorithms scale exponentially in the worst case with the number of integer and binary variables which can make the computation of a global optimum prohibitively expensive. In this case, algorithms can provide the best feasible solution found within a timeout along with a lower bound on the global optimum. 

\section{Experimental Evaluation}
\begin{figure}[htb]
    \centering
    \subfloat[\keydoor-A: $\epsilon = 0$]{\includegraphics[width=0.49\linewidth]{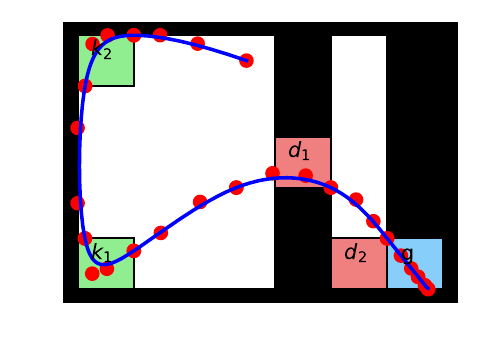}} 
    \subfloat[\keydoor-B: $\epsilon = 0.2$]{\includegraphics[width=0.49\linewidth]{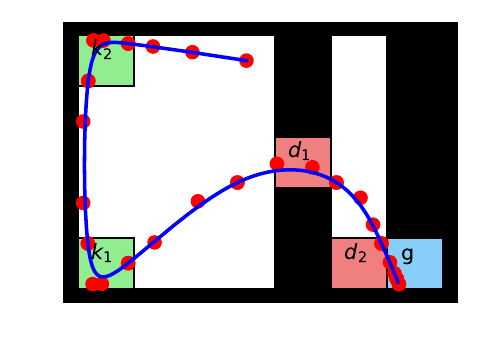}}
    \caption{Non-robust and robust solutions for the \keydoor\;benchmark. }
    \label{fig:key-door}
\end{figure}
\begin{figure}[htb]
    \centering
    \includegraphics[width=0.75\columnwidth]{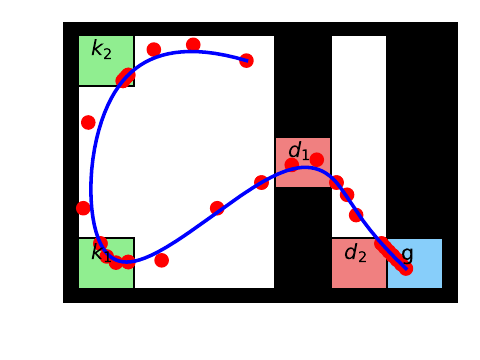}
    \caption{\keydoor-F. Non-uniform solution with discrete time encoding $\mathbb{T} = \{0.1, 0.7, 1.3, 2\}$. Uniform solutions must spend at least a time unit within both $k_1$ and $k_2$ regions, the non-uniform spline is able select shorter durations for each of these regions which achieves lower cost. }
    \label{fig:key-door-nonuniform}
\end{figure}
\begin{figure}[tb]
    \centering
    \includegraphics[width=0.9\columnwidth]{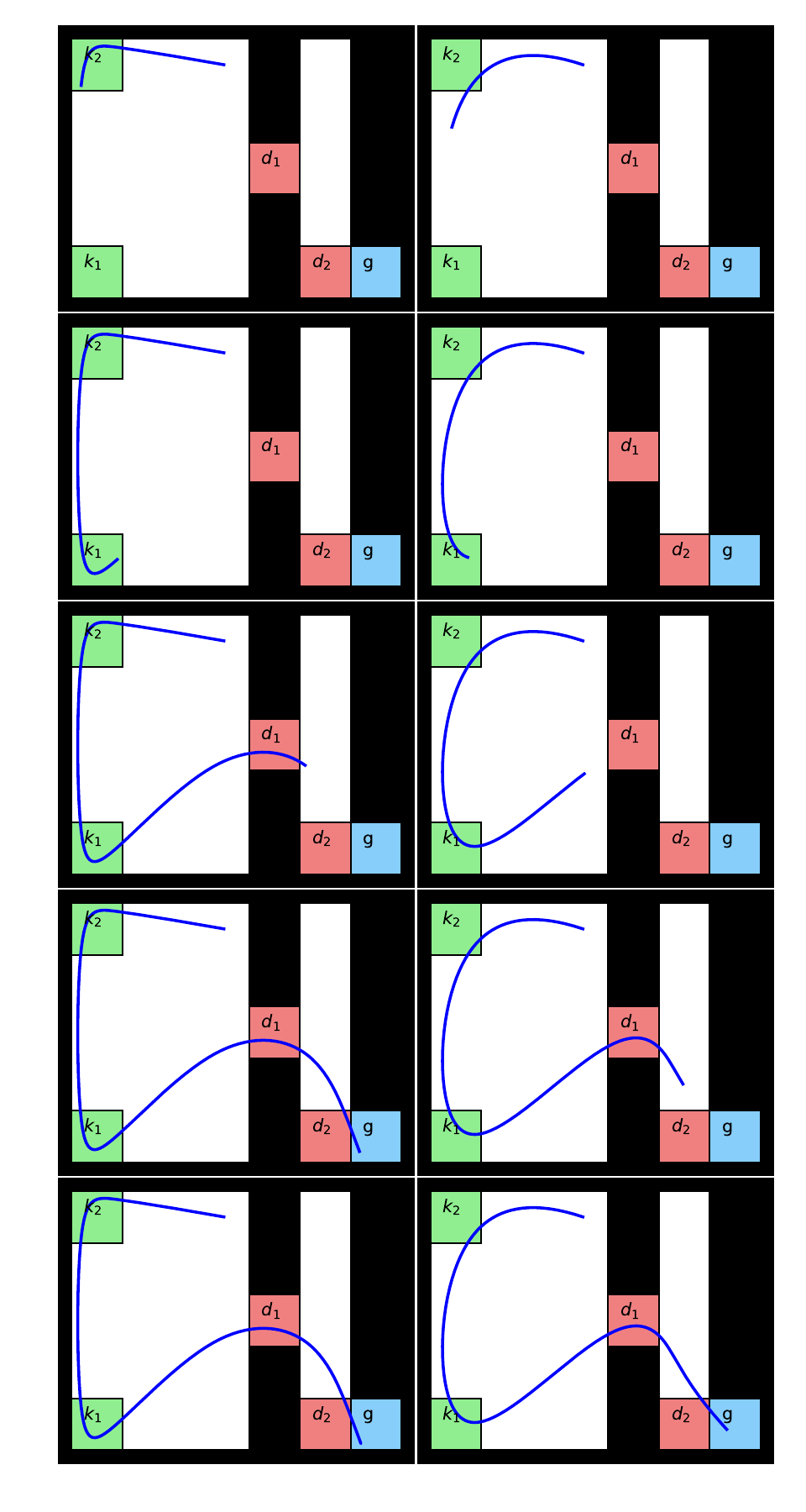}
    \caption{Comparison between \keydoor-B (left) and \keydoor-E (right) solutions at $t=2, 4, 6, 8, 9$. As \keydoor-E is non-uniform, the solution spends less time in the $k_1$ and $k_2$ regions and more time in transit between regions. This achieves lower cost with the same spline parameters but is more computationally challenging to solve for.}
    \label{fig:key_door_comparison}
\end{figure}

We implemented our method in Python using Gurobi\footnote{[Online]. Available: https://www.gurobi.com/} to solve each optimization problem. Each problem is solved to global optimality unless the solver exceeds a 10 minute timeout. The following experiments were all performed using a laptop running Ubuntu 22.04 with a 16 core i7-11800H processor at 2.30GHz and 32GB of ram. Parameters for each problem were selected manually and can be tuned for varying performance. Implementation is available at https://github.com/sjwil/stlbezier.

\subsection{2D Benchmarks}
We first consider a variety of benchmark problems in a 2D setting, which could model a planar robot or vehicle with non-holonomic dynamics. \keydoor\;originates from \cite{kurtz_temporal_2023} and requires the system to pick up keys before passing through associated doors in order to reach a final goal region, all while avoiding walls. Formally, the specification is 
\begin{multline}
    \formula = (\neg door_1 \STLu{[0,t_f]} key_1) \land (\neg door_2 \STLu{[0, t_f]} key_2) \\ \land \STLf{[0, t_f]}goal \land \STLg{[0, t_f]} \neg wall.
\end{multline}

\doorpuzzle\;is a similar benchmark from \cite{vega-brown_admissible_2018} that increases the number of key-door pairs to 5 and features a more complex environment. 

\tasks\; demonstrates derivative predicates. The system must visit an early deadline task ($a$), visit two task regions ($t_1, t_2$) before reaching a final goal $g$, all while avoiding walls. Additionally, there are predicates for low acceleration $a^{lb}$ and high acceleration $a^{ub}$ which place bounds on the second derivative of the spline. The high acceleration $a^{ub}$ models a maximum comfortable acceleration rather than a hard constraint, the system is allowed to exceed this bound as long as it returns to low acceleration within 4 seconds.  
\begin{multline}
    \formula = \STLf{[0, 4]}a \land \STLf{[0, t_f]} g \land \bigwedge_{i=1}^2\neg g \STLu{[0, t_f]} t_i \\ \land \STLg{[0, t_f]} \neg w \land \STLg{[0, t_f]}(\neg a^{ub} \Rightarrow \STLf{[0, 4]}a^{lb})
\end{multline}
For each benchmark problem, we have the choice of the degree of smoothness $C^d$, the spline order $k$, the number of segments $l$, the cost function design $J$, whether the spline is uniform or non-uniform, and whether we use continuous $\tdelta_j$ or design a time set $\mathbb{T}$ for non-uniform splines. Table~\ref{tab:parameters} displays the selected parameters for each problem instance. Increasing the spline order and number of segments typically makes the constraints easier to satisfy but introduces additional variables which requires more solve time. These parameters need to be fine-tuned for each benchmark problem which requires some experimentation and expert knowledge. Table~\ref{tab:comparison} displays the solve time and resulting costs for each solution. The cost function for each, unless otherwise specified, is the $L^2$ norm difference between adjacent control points and the first and second derivatives. The costs of solutions with different spline parameters are incomparable as the spline parameters directly influence the cost calculation. However, it is still a useful metric to compare solutions with the different time encodings and to examine the impact of $\epsilon$ on solution quality. 

\subsection{Robust Trajectories}
Figure~\ref{fig:key-door} demonstrates the utility of our approach on the \keydoor\;benchmark. By considering $\epsilon$-robust spline trajectories, we solve paths that are smooth and guarantee continuous time satisfaction both for the solved path and for any path within a small distance. This makes our paths suitable for trajectory tracking as any worst-case error could be directly incorporated into the planner. Solve times for the $\epsilon$-robust spline (\keydoor-B) and the non-robust spline (\keydoor-A) are extremely similar, robustness does not come at a high computational penalty. However, too large of a value of $\epsilon$ can make the problem infeasible. The $\epsilon$-robust spline results in increased cost which is to be expected as the spline must maintain further distance from the walls and ensure a higher degree of satisfaction for any segment chosen to satisfy a signal predicate. 
\begin{figure}[tb]
    \centering
    \subfloat[\small \tasks-A]{
    \begin{tabular}[b]{c}
    \includegraphics[width=0.45\linewidth]{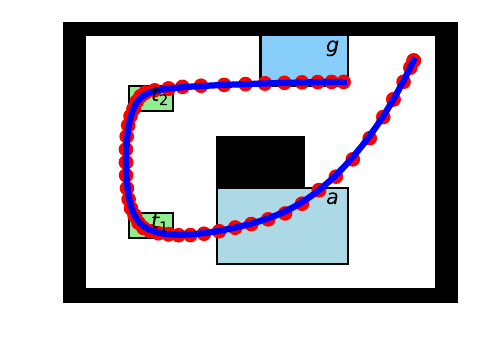} \\
    \includegraphics[width=0.45\linewidth]{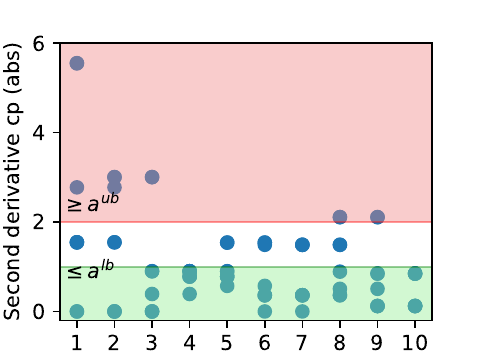}
    \end{tabular}
    } 
    \subfloat[\small \tasks-B]{
    \begin{tabular}[b]{c}
    \includegraphics[width=0.45\linewidth]{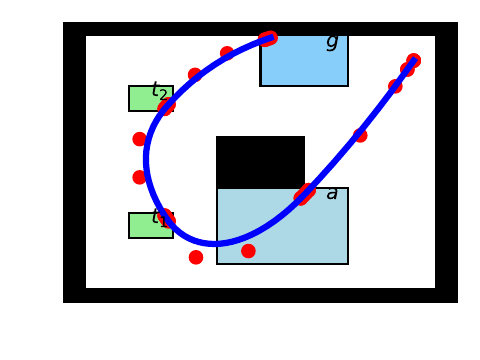} \\ 
    \includegraphics[width=0.45\linewidth]{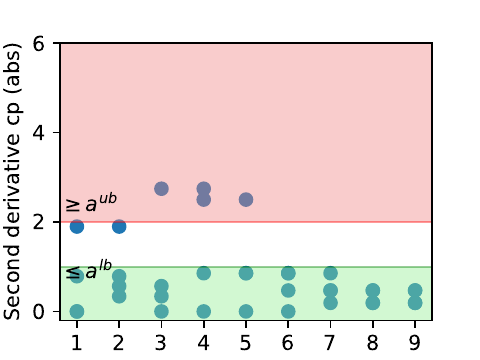}
    \end{tabular}
   }
    \caption{Uniform and non-uniform solutions for the \tasks\;benchmark. For \tasks-A, the control points of the second derivative of the spline for segments 1, 2, 3, 8, and 9 do not satisfy the predicate $a^{ub}$ while segments 4, 10 satisfy the predicate $a^{lb}$. For \tasks-B, segments 3, 4, 5 do not satisfy the predicate $a^{ub}$. }
    \label{fig:dpredicate}
\end{figure}

\subsection{Encoding Non-uniform time}
Figures \ref{fig:key-door-nonuniform}, \ref{fig:key_door_comparison} display non-uniform solutions for the same \keydoor\; benchmark using the same spline parameters. As uniform splines require each segment to have equal time duration and the constraints for a signal predicate requires an entire segment to remain within the associated polytope, uniform solutions can be inefficient with time causing higher fluctuations in velocity, acceleration, and higher order derivatives than strictly necessary. In this benchmark, the $k_1$ and $k_2$ regions are relatively small compared to the distances the spline must travel outside of the regions. In the solution of \keydoor-F, the optimizer chooses the smallest time possible for the segment within the $k_2$ region, allowing it to pass through much quicker than both solutions in Figure~\ref{fig:key-door}. This results in much lower cost even though all splines are defined with the same number of segments and order. This comparison is clearer in Figure~\ref{fig:key_door_comparison} which displays both solutions at various time points. The non-uniform solution passes through the $k_2$ region much faster than the uniform solution, but lags behind towards the end of the trajectory. This allows the non-uniform solution to have lower acceleration and stay at a more constant velocity, which reduces cost.   

The problems \keydoor-C-F test the two presented time encodings for non-uniform splines. Specifically, \keydoor-C and \keydoor-D use the continuous encoding while \keydoor-E and \keydoor-F use the discrete encoding. Although the solution space for the continuous encoding is a superset of the solution space for the discrete encoding, in practice the discrete encoding was more efficient in both time and solution cost. In particular, \keydoor-D and \keydoor-F only differ in the choice of time encoding, but \keydoor-F was able to find a lower cost solution in 12.97 seconds while \keydoor-D times out after 10 minutes with a higher cost feasible solution. Even restricting the continuous time range to a small range of $[0.9, 1.1]$, as was done for \keydoor-C, incurs a higher time penalty relative to the solution time of \keydoor-F. The \keydoor-C problem also fails to improve on the cost relative to the \keydoor-B solution which uses the same spline parameters, even though the solution for \keydoor-C is a feasible solution for the \keydoor-B problem. Finally, the choice of $L^d$ norm has a significant impact on solve time as the $L^1$ norm is a linear objective while the $L^2$ norm is a quadratic objective. The \keydoor-E problem takes significantly longer than \keydoor-F (costs are incomparable between the two solutions due to the different norms) despite using the exact same spline parameters otherwise and finding similar solutions. 
\begin{figure}[tb]
    \centering
    \includegraphics[width=0.85\columnwidth]{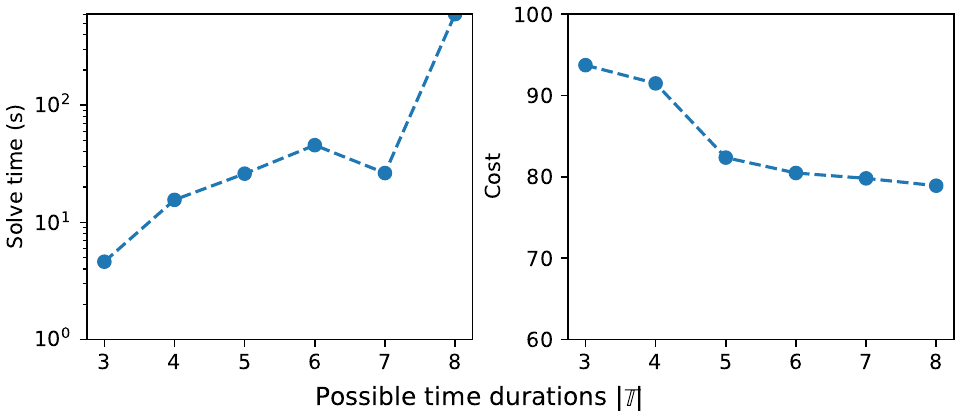}
    \caption{Solve time and cost scaling of the \keydoor\; benchmark with increasing $|\mathbb{T}|$. Possible values for each $\tdelta_j$ are linearly spaced in the interval $[0.1, 2]$. }
    \label{fig:key_door_scaling}
\end{figure}

We analyze the computational cost of the discrete time encoding in Figure~\ref{fig:key_door_scaling}. For each data point, we solve the \keydoor\; benchmark using the same parameters as \keydoor-F, except we design $\mathbb{T}$ to be $n$ linearly interpolated points in the interval $[0.1, 2]$. We increase $n$ until the solver exceeds a 10 minute deadline. Increasing $n$ reduces cost with diminishing returns, but incurs exponential growth in the solve time. This suggests some prior knowledge of the problem is useful for designing appropriate small sets $\mathbb{T}$.  

These results suggest the discrete encoding should be used over the continuous encoding. The continuous encoding with a small time range fails to improve cost relative to a uniform spline solution while also taking significantly more solve time, and the continuous encoding with a large time range performs worse in both solve time and solution quality than the discrete encoding. The discrete encoding results in lower cost solutions, but further work is needed to make the solution time of the discrete encoding more competitive with uniform splines. The varying performance of our method on the same problems with different spline parameters highlights the need for parameter tuning. Prior knowledge of the problem along with expert knowledge of how to tune these parameters appropriately is helpful to achieve good performance on new problems.
\begin{table}[tb]
\centering
\small
\begin{tabular}{r l}
Benchmark & Parameters \\
\toprule
Default & $\epsilon=0.2, L^2, l=9, k=3, d=2$ \\
\cmidrule(lr){1-2}
\keydoor-A & U, $\epsilon=0$ \\
\keydoor-B & U \\
\keydoor-C & NU, $L^1, \tdelta_j \in [0.9, 1.1]$ \\
\keydoor-D & NU, $L^1, \tdelta_j \in [0.1, 2]$ \\
\keydoor-E & NU, $\mathbb{T} = \{0.1, 0.7, 1.3, 2\}$ \\
\keydoor-F & NU, $L^1, \mathbb{T} = \{0.1, 0.7, 1.3, 2\}$ \\
\keydoor-G & U, $k=1, d=0$ \\
\cmidrule(lr){1-2}
\doorpuzzle-A & U, $L^1,l=28,k=1,d=0$ \\
\doorpuzzle-B & U, $L^1,l=30,k=5$ \\ 
\cmidrule(lr){1-2}
\tasks-A & U, $\epsilon=0.1, L^1,l=10, k=5,d=3$ \\
\tasks-B & NU, $\epsilon=0.1, L^1, l=9, k=3, d=3,$ \\ &  $\mathbb{T} = \{0.1, 0.95, 2\}$ \\
\bottomrule
\end{tabular}
\caption{Parameters for each benchmark problem. Each problem uses the default parameters listed unless specified otherwise. U refers to uniform spline, NU refers to non-uniform spline. }
\label{tab:parameters}
\end{table}

\begin{table}[tb]
\centering
\small
\begin{tabular}{ r  c  c  c  c}
Benchmark & Figure & Solve time (s) & Cost \\
\toprule
\keydoor-A & \ref{fig:key-door}(a) & 0.82 & 109.33 \\
\keydoor-B & \ref{fig:key-door}(b) & 0.88 & 127.71 \\ 
\keydoor-C & - & 18.59 & 132.83 & \\
\keydoor-D & - & T/O & 103.92 & \\
\keydoor-E & \ref{fig:key_door_comparison} & 41.87 & 73.41 & \\
\keydoor-F & \ref{fig:key-door-nonuniform} & 12.97 & 91.48 \\
\keydoor-G & - & 0.70 & 21.91 \\
\cmidrule(lr){1-4}
\doorpuzzle-A & \ref{fig:door_puzzle}(a) & 37.3 & 82.32 \\
\doorpuzzle-B & \ref{fig:door_puzzle}(b) & 312.76 & 594.48 \\
\cmidrule(lr){1-4}
\tasks-A & \ref{fig:dpredicate}(a) & 4.63 & 75.92 \\
\tasks-B & \ref{fig:dpredicate}(b) & 148.8 & 53.66 \\
\bottomrule
\end{tabular}
\caption{Benchmark solve times and costs. Costs are only comparable between problems of the same benchmark type with the same spline parameters. T/O refers to the solver exceeding the 10 minute deadline, though a cost is still displayed as long as a feasible solution was found. }
\label{tab:comparison}
\end{table}

\subsection{Spline degree}
Solving for $C^d$ B\'ezier splines comes at a computational cost relative to piecewise-linear trajectories, which is to be expected as the program requires linear variables in the control points of the spline. This encoding does not come at a significant computational cost for simpler problems, seen as the solve time of \keydoor-G is only slightly less than any of the uniform solutions with higher degree. For the \doorpuzzle\; benchmark, this comes at a significant computational cost as the \doorpuzzle-A problem is solved in roughly an order of magnitude less time than \doorpuzzle-B. 

\subsection{Derivative Predicates}
We demonstrate usage of derivative predicates using the \tasks\; benchmark, solution displayed in Figure \ref{fig:dpredicate}. We constrain the first segment to start far from the early deadline task region $a$ with zero velocity and acceleration. As \tasks-A is uniform and therefore needs to reach the early deadline task region in few segments, this causes the first few segments to exceed the higher acceleration bound $a^{ub}$, so all control points of the second derivative of a future segment within four seconds must be entirely within the lower acceleration bound $a^{lb}$ by the specification. This behavior occurs again at the end of the trajectory, where the system must exceed the higher acceleration bound in order to reach the final goal region $g$ in time. For the non-uniform solution \tasks-B, it requires fewer segments and the solver is able to assign small $\tdelta$ for each task region. It still exceeds the high acceleration bound $a^{ub}$, though it does so in the middle of the path rather than the beginning. The acceleration is lower on average for the non-uniform solution. By incorporating derivative predicates, we can model a broader range of behavior than simple upper and lower bounds. 

\section{Trajectory Tracking Comparison} \label{sec:tracking}

\begin{figure}[tb]
    \centering
    \includegraphics[width=\linewidth]{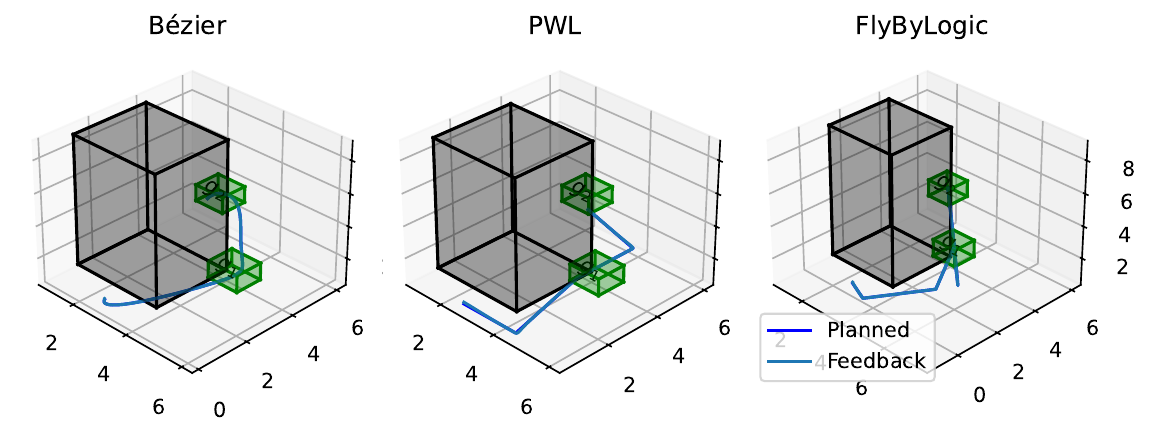} \\
    \includegraphics[width=\linewidth]{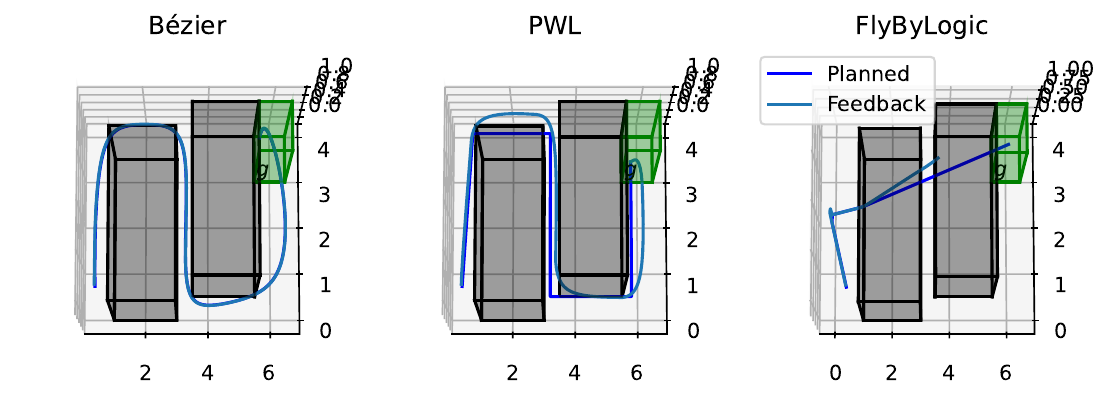}
        \caption{Planned and tracked trajectories for \quadgoals\;(top) and \quadmaze\;(bottom) using the proposed method, PWL \cite{sun_multi-agent_2022}, and FlyByLogic \cite{pant_fly-by-logic_2018}.}
    \label{fig:quad_trajectories}
\end{figure}

\begin{figure}[tb]
    \centering
    \includegraphics[width=\linewidth]{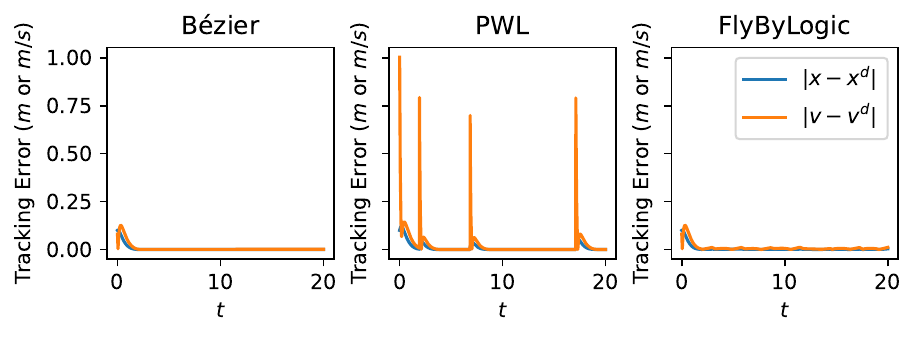}  \\
    \includegraphics[width=\linewidth]{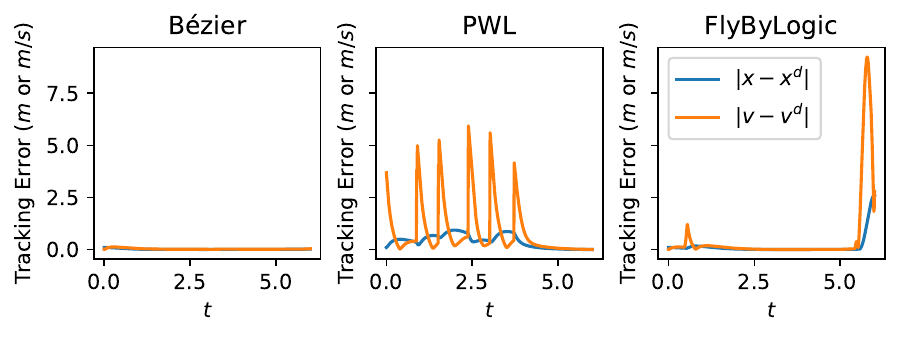}
    \caption{Position and velocity error over time between the reference and actual trajectory using a finite-time stable tracking controller \cite{hamrah_finite-time_2022} for the \quadgoals\;(top) and \quadmaze\;(bottom) problems.}
    \label{fig:quad_errors}
\end{figure}

\begin{figure}[tb]
    \centering
    \includegraphics[width=\linewidth]{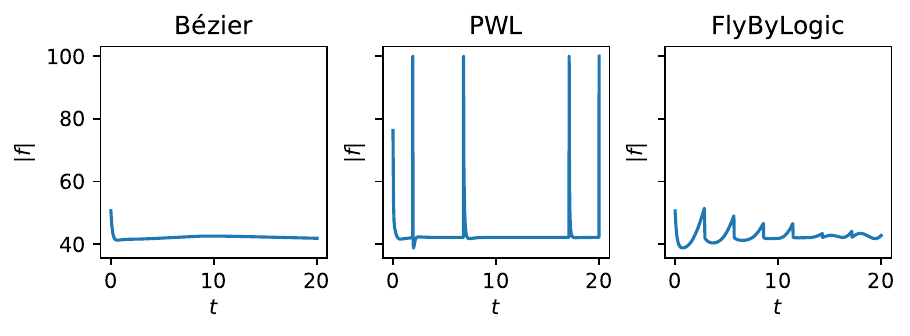} \\
    \includegraphics[width=\linewidth]{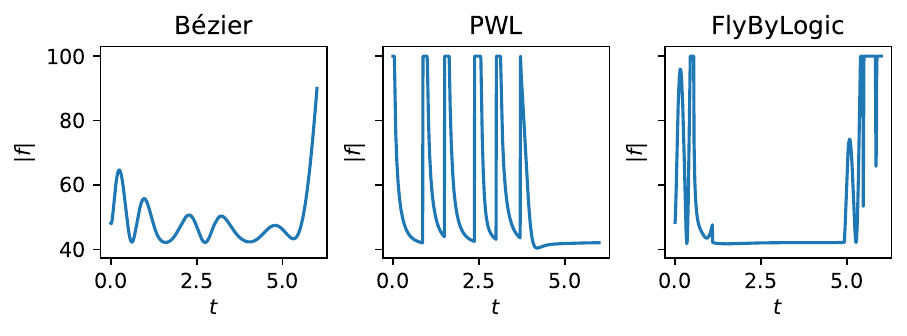}
    \caption{Magnitude of the thrust values of the tracking controller for each method for the \quadgoals\;(top) and \quadmaze\;(bottom) problems. Thrust saturates at $100$ to model real-world actuation limits.}
    \label{fig:quad_thrust}
\end{figure}

\begin{figure}
    \centering
    \includegraphics[width=0.5\linewidth]{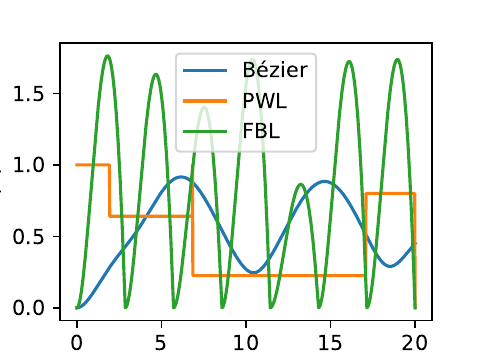}
    \caption{Velocity of each planned trajectory for the \quadgoals\;problem.}
    \label{fig:quad_v}
\end{figure}

We demonstrate the advantages of B\'ezier spline trajectories relative to the piecewise linear ones produced by Sun et al. \cite{sun_multi-agent_2022} and the power basis polynomial splines produced by Pant et al. \cite{pant_fly-by-logic_2018} for the domain of quadrotor trajectory tracking. Our method directly extends Sun et al. \cite{sun_multi-agent_2022} from piecewise-linear trajectories to B\'ezier splines and is a natural comparison to demonstrate a domain where B\'ezier spline trajectories are more desirable. Pant et al. \cite{pant_fly-by-logic_2018} also produce spline trajectories for a quadrotor to follow, albeit by maximizing a smooth approximation of the non-convex quantitative semantics $\rho$ which can get stuck in local optima. We use a trajectory tracking controller with simulated quadrotor dynamics to track the trajectories planned by each method, comparing solve time, tracking error, and control effort.

\subsection{Quadrotor Dynamics}
We use a standard model of a quadrotor without drag forces presented in \cite{mellinger_minimum_2011}. We fix the inertial coordinate frame $\inertialframe$ in space and define the body-fixed frame $\quadframe$. Let $\quadx \in \mathbb{R}^3$ denote position of the body-fixed frame in the inertial frame, $\quadv \in \mathbb{R}^3$ denote the quadrotor velocity, $\quadR \in \SOthree$ to be the orientation, and $\quadw \in \mathbb{R}^3$ denote the angular velocity in the body-fixed frame. Let $m \in \mathbb{R}$ denote the mass, $\quadinertia \in \mathbb{R}^{3 \times 3}$ denote the inertial matrix, let $e_3 = \begin{bmatrix} 0 & 0 & 1 \end{bmatrix}^T$ denote the third standard basis, and let $\quadforce \in \mathbb{R}$ denote the force input and $\tau \in \mathbb{R}^{3}$ denote the torque input. The quadrotor dynamics follow. 
\begin{equation}
\begin{aligned}\label{eq:quad_dynamics}
    \dot{\quadx} &= \quadv, \quad &\dot{\quadv} &= ge_3 - \frac{\quadforce}{m}\quadR e_3 \\
    \dot{\quadR} &= \quadR \hat{\quadw}, &\quad \dot{\quadw} &= \quadinertia^{-1}(\quadw \times \quadinertia \quadw + \tau)
\end{aligned}
\end{equation}

This quadrotor model is differentially flat \cite{mellinger_minimum_2011,faessler_differential_2018}, meaning the state and inputs of the quadrotor can be written as an algebraic function of the flat output $\sigma = [\quadx, \quadyaw]$ and a finite number of derivatives, where $\quadyaw \in \mathrm{S}$ is the yaw angle. Any sufficiently smooth trajectory planned in the flat output space is guaranteed to be dynamically feasible. 

\subsection{Tracking Comparison}
As the quadrotor model (\ref{eq:quad_dynamics}) is differentially flat with flat output $\sigma = [\quadx, \quadyaw]$, we can directly recover the quadrotor's reference state and input trajectory from any trajectory of $\sigma$ that is $C^4$ in $\quadx$ and $C^2$ in $\quadyaw$. Section \ref{sec:encoding} describes constraints for a B\'ezier spline $\spline$ to satisfy the required smoothness and satisfy an STL formula $\formula$ over the flat output space, which makes our method well-suited to generate such trajectories. 

The specification for the \quadgoals\;comparison has the quadrotor reach two goals in order while avoiding a central wall. 
\begin{multline}
    \formula = \STLf{[0, t_f]}goal_1 \land \STLf{[0, t_f]}goal_2 \\ \land \neg goal_2 \STLu{[0, t_f]} goal_1 \land \STLg{[0, t_f]} \neg wall
\end{multline}
We plan a $C^4$ B\'ezier spline using our method for the flat output $\sigma = [\quadx, \quadyaw]$, setting $\quadyaw = 0$ throughout as the specification does not depend on the yaw angle, and leverage the finite-time stable tracking controller presented in \cite{hamrah_finite-time_2022} to track the reference trajectory. For this example, we compare tracking performance using this controller between the B\'ezier spline planned by our method and a piecewise-linear trajectory planned using the related method presented in \cite{sun_multi-agent_2022}. We use the same number of segments, constants, and gain values for the controller for all methods. The relevant constants and gain values used for the controller defined in \cite{hamrah_finite-time_2022} are displayed in Table~\ref{tab:constants}. 
\begin{table}[tb] 
\centering
\small
    \begin{tabular}{c c c c} 
    $dt=0.01$ & $|f_{\max}|=100$ & $\kappa = 0.001$ & $P=I \cdot 20$ \\ 
    $k_1 =1.2$ & $k_2 = 1.1$ & $k_3 = 1.0$ & $p = \frac{21}{17}$ \\
    & $\beta = 0.05$ & $\Gamma=0.1$ & \\ \bottomrule 
\end{tabular}
\caption{Constants for the quadrotor tracking controller. }
\label{tab:constants}
\end{table}

Table \ref{tab:quadrotor} displays the number of binary and continuous variables for each formulation. The disparity in binary variables between our method and the PWL method is an implementation detail, the methods use the same encoding however the PWL method treats all disjunctions in a unified manner while we separate out the binary variables introduced from each temporal operator into individual cases, which allows us to avoid defining some extraneous variables. Our method uses significantly more continuous variables than PWL as each segment has $k=7$ control points per segment while PWL can define each segment as a single waypoint and time. Additionally, we define continuous variables for the derivatives of the spline to constrain it to be $C^4$, and both methods use auxiliary continuous variables to encode the cost function. FlyByLogic only needs to define continuous variables for each control point of the spline and encodes satisfaction with a non-convex cost function, a smooth approximation of the quantitative semantics, instead of incorporating binary constraints.

Figure~\ref{fig:quad_trajectories} displays planned and tracked trajectories using each planning method. While the tracked trajectories are visually close to the planned trajectories for each method, Figures~\ref{fig:quad_errors}, \ref{fig:quad_thrust}, and \ref{fig:quad_v} show the advantages of the proposed method. Due to the discontinuous velocity of the trajectories produced by the PWL method, the controller frequently saturates the input thrust when switching between segments. It is unable to instantaneously respond to the change in velocity and overshoots the planned trajectory. When tracking the $C^4$ B\'ezier spline planned using our method, the controller is much smoother, does not approach the actuation limits, and has much lower RMSE error. The planned trajectory from the FlyByLogic planner explicitly optimizes a smooth approximation of the quantitative semantics $\rho$, yet only achieves $\rho = 0.0327$ while both the proposed and PWL methods guarantee $\epsilon$-robustness with $\epsilon=0.2$. FlyByLogic additionally does not penalize high velocities or higher order derivatives, which results in a trajectory that requires higher average velocity than either other method, despite achieving the same specification over the same time duration. 

The \quadmaze\;problem uses a simpler specification but a more challenging environment as the quadrotor needs to navigate through a tight corridor to reach a goal within a short deadline. 
\begin{equation}
    \formula = \STLf{[0, t_f]}goal \land \STLg{[0, t_f]} \neg wall 
\end{equation}
We use the same controller as above to track planned trajectories from each method. Due to the short horizon, the quadrotor must achieve higher velocity which is challenging for the PWL method and results in high tracking error throughout. This high tracking error causes the tracked trajectory to intersect with the second obstacle at $t=2.51$, violating the specification. FlyByLogic fails to find a satisfying solution due to the non-convex formulation and produces a local optimum where the quadrotor waits near the starting position until the final segment of the spline, which cuts through both obstacles to reach the goal. In comparison, our method is guaranteed to solve to global optimality for uniform splines due to the MICP formulation, and any feasible solution of our method produces a spline that is $\epsilon$-robust. As our method directly penalizes large velocities, accelerations, and higher order derivatives, it is significantly easier to track and exhibits similar low tracking error to the previous example, while both related methods exhibit large error.

\begin{table}[]
    \centering
    \begin{tabular}{rccc}
        & B\'ezier & PWL & FlyByLogic  \\
        \toprule
        \multicolumn{4}{c}{\quadgoals} \\ 
        \cmidrule(lr){1-4}
        $x$ RMSE & $\mathbf{0.008}$ & $0.014$ & $\mathbf{0.008}$\\
        $v$ RMSE & $\mathbf{0.012}$ & $0.051$ & $\mathbf{0.012}$\\
        Average $|v|$ & $0.538$ & $\mathbf{0.486}$ & $0.892$ \\
        Solve Time $(s)$ & $0.808$ & $\mathbf{0.053}$ & $0.398$\\
        \# of binary variables & $158$ & $238$ & $0$\\
        \# of continuous variables & $777$ & $116$ & $21$\\

        \multicolumn{4}{c}{\quadmaze} \\
        \cmidrule(lr){1-4}
        $x$ RMSE & $\mathbf{0.015}$ & $0.249$ & $0.254$\\
        $v$ RMSE & $\mathbf{0.024}$ & $0.759$ & $1.027$\\
        Average $|v|$ & $2.545$ & $2.397$ & $\mathbf{1.299}$ \\
        Solve Time $(s)$ & $1.149$ & $\mathbf{0.080}$ & $0.309$ \\
        \# of binary variables & $191$ & $231$ & $0$\\
        \# of continuous variables & $1221$ & $138$ & $33$\\
        \cmidrule(lr){1-4}
    \end{tabular}
    \caption{Errors and solve times for the trajectory tracking comparison.}
    \label{tab:quadrotor}
\end{table}

\section{Conclusion}

We presented an approach that encodes the $\epsilon$-robust satisfaction of a $C^d$ B\'ezier spline for an STL formula $\formula$ as a variety of constrained optimization problems, exploring two different encodings for non-uniform splines. We demonstrated our approach on a variety of benchmark problems, showing the low time cost of $\epsilon$-robustness, usage of derivative predicates, and the computational challenges of non-uniform time encodings. Finally, we compared trajectory tracking performance for a quadrotor system against trajectories planned by related methods, demonstrating superior tracking performance. As a future direction, we plan to adapt our method to online planning to handle dynamic obstacles and adapt to tracking error.

\section*{Acknowledgments} No generative AI tools were used in the drafting of this paper or the programming of experimental results therein. 

\bibliographystyle{ieeetr}
\bibliography{bib/Automata,bib/Books,bib/CPS,bib/NonGTMotionPlanning}

\newpage
\appendix
\section{Constraints for Temporal Operators}
The Boolean semantics for STL follow \cite{maler_monitoring_2004}. 
\begin{subequations}
\begin{align}
    &\signal \vDash \predicate & \Leftrightarrow &(\signal, 0) \vDash \predicate \\
    &(\signal, t) \vDash \predicate & \Leftrightarrow &\predicate(\signal(t)) \geq 0 \\
    &\signal \vDash \dpredicate & \Leftrightarrow &(\diff[d]{\signal}{t}, 0) \vDash \predicate \\
    &\signal \vDash \neg \dpredicate & \Leftrightarrow &(\diff[d]{\signal}{t}, 0) \nvDash \predicate \\
    &(\signal, t) \vDash \neg \predicate & \Leftrightarrow &(\signal, t) \nvDash \predicate \\
    &(\signal, t) \vDash \formula_1 \land \formula_2& \Leftrightarrow &(\signal, t) \vDash \formula_1 \land (\signal, t) \vDash \formula_2 \\
    &(\signal, t) \vDash \formula_1 \lor \formula_2 & \Leftrightarrow &(\signal, t) \vDash \formula_1 \lor (\signal, t) \vDash \formula_2 \\
    &(\signal, t) \vDash \STLf{[a, b]} \formula & \Leftrightarrow & \exists t' \in [t + a, t + b], (\signal, t') \vDash \formula \\
    &(\signal, t) \vDash \STLg{[a, b]} \formula & \Leftrightarrow &\forall t' \in [t + a, t + b], (\signal, t') \vDash \formula \\
    &(\signal, t) \vDash \formula_1 \STLu{[a, b]} \formula_2 \!\!\!\! & \Leftrightarrow &\exists t' \in [t + a, t + b], (\signal, t') \vDash \formula_2 \\
    &&& \land \forall t'' \in [t, t'], (\signal, t'') \vDash \formula_1 \nonumber  \\
    & (\signal, t) \vDash \formula_1 \STLr{[a, b]} \formula_2 \!\!\!\! & \Leftrightarrow &\forall t' \in [t + a, t + b], (\signal, t') \vDash \formula_2 \\
    &&& \lor \exists t'' \in [t, t'], (\signal, t'') \vDash \formula_1 \nonumber
\end{align}
\end{subequations}

The encoding of temporal operators are identical to those presented in 
\cite{sun_multi-agent_2022}, for completeness we present the encoding rules below. Recall the Boolean variables introduced for signal predicates, negated signal predicates, derivative predicates, and negated derivative predicates from Section~\ref{sec:encoding}. The encodings for temporal operators (along with conjunction and disjunction) are defined inductively on the introduced Boolean variables for each subformula. Conjunctions and disjunctions simply introduce a Boolean variable for each segment $j \in \{1, \hdots, l\}$ where $z_j^{\formula_{1} \land \formula_{2}} = z_j^{\formula_{1}} \land z_j^{\formula_{2}}$, and $z_j^{\formula_{1} \lor \formula_{2}} = z_j^{\formula_{1}} \lor z_j^{\formula_{2}}$. 

Temporal operators are handled as follows
\begin{align}
    z_j^{\STLg{[a, b]}\formula} &= \bigwedge_{j' = 1}^{l}([t_{j'}, t_{j'+1}] \cap [t_{j}+a, t_{j}+b] \neq \emptyset \Rightarrow z_{j'}^{\formula}) \\ 
    z_j^{\STLf{[a,b]}\formula} &= (t_{j+1} - t_j \leq b - a) \nonumber \\ &\land \bigvee_{j'=1}^{l}([t_{j'}, t_{j'+1}] \cap [t_{j+1} + a, t_{j} + b] \neq \emptyset \land z_{j'}^{\formula}) \\
    z_j^{\formula_1 \STLu{[a, b]} \formula_2} &= (t_{j+1} - t_j \leq b - a) \nonumber \\ &\land \bigvee_{j'=1}^{l} \left([t_{j'}, t_{j'+1}] \cap [t_{j+1} + a, t_{j} + b] \neq \emptyset \land z_{j'}^{\formula_2} \nonumber \right. \\
    & \left. \land \bigwedge_{j'' = 1}^{j'-1}([t_{j''}, t_{j''+1}] \cap [t_j, t_{j+1} + b] \neq \emptyset \Rightarrow z_{j''}^{\formula_1}) \right) \\ \displaybreak
    z_j^{\formula_1 \STLr{[a, b]} \formula_2} &= \bigwedge_{j'=1}^{l} \left( ([t_{j'}, t_{j'+1}] \cap [t_j + a, t_{j+1} + b] \neq \emptyset \Rightarrow z_{j'}^{\formula_2}) \right. \nonumber \\
    & \left. \lor \bigvee_{j'' = 1}^{j' - 1}([t_{j''}, t_{j'' + 1}] \cap [t_{j+1}, t_{j+1} + b] \neq \emptyset \land z_{j''}^{\formula_1} \right) 
\end{align}
Now, we provide the proofs for the lemmas regarding derivative predicates. 

\begin{proof}[Proof of Lemma~\ref{lemma:dap}]
    Recall by Lemma~\ref{lemma:bezier_derivative} the $d$-th derivative of a B\'ezier spline is a B\'ezier spline of degree $k-d$, where each segment $j$ has control points $i \in \{0, \hdots, k - d\}$:
    \begin{equation}
        \frac{k!}{(\tdelta)^d(k-d)!}\sum_{\nu = 0}^{d}\binom{d}{\nu}(-1)^{\nu + d}p^j_{i+\nu}
    \end{equation}
    By (\ref{eq:dcontrolpoint}), this is equivalent to 
    \begin{equation}
        \frac{k!p_i^{j(d)}}{(\tdelta)^d(k-d)!}.
    \end{equation}
    The remainder of the argument is identical to the proof of Lemma~\ref{lemma:ap}. Consider the polytope $P:= \{x \in \domain \OR \bigwedge_{o=0}^m (b^{(o)}-A^{(o)}\cdot x - \epsilon||A^{(o)}||_2 \geq 0)\}$ which is obtained by shrinking each face of $\poly(A, b)$ by $\epsilon$ along their normal vector. By (\ref{eq:lcf_dap}), each control point of the $d$-th derivative is chosen to be within $P$. By (\ref{eq:bern_convex}-\ref{eq:bern_convex_2}), the value of the segment $\diff[d]{b^j(t)}{t}$ for $t \in [t_j, t_{j + 1}]$ is a convex combination of the control points and therefore contained within $P$ as $P$ is convex. It follows that $B_{\epsilon}\left(\diff[d]{b^j(t)}{t}\right) \subseteq \poly(A, b)$ for all $t \in [t_j, t_{j+1}]$. 
\end{proof}

\begin{proof}[Proof of Lemma~\ref{lemma:negdap}]
    By the same argument as the proof of Lemma~\ref{lemma:dap}, $\frac{k!p_i^{j(d)}}{(\tdelta)^d(k-d)!}$ is equivalent to the control points of the $d$-th derivative of the $j$-th segment of the B\'ezier spline. The remainder of the argument is identical to the proof of Lemma~\ref{lemma:negap}. 
    
    There exists $o \in \{1, \hdots, m\}$ where each  control point of the $d$-th derivative is within the half-space $P := \{x \in \domain \OR b^{(o)}-A^{(o)}\cdot p_i^j - \epsilon||A^{(o)}||_2 \geq 0\}$. By (\ref{eq:bern_convex}-\ref{eq:bern_convex_2}), the value of the segment $\diff[d]{b^j(t)}{t}$ for $t \in [t_j, t_{j + 1}]$ is a convex combination of the control points and therefore also contained within this half-space. As $P$ was obtained by moving a face of $\poly(A, b)$ by $\epsilon$ along it's outward facing normal vector, each point within this half-space is at least $\epsilon$ away from $\poly(A, b)$. Therefore, for all $t \in [t_j, t_{j + 1}]$ we have $B_{\epsilon}\left(\diff[d]{b^j(t)}{t}\right) \cap \poly(A, b) = \emptyset$.
\end{proof}

Finally, we prove any spline $\spline$ satisfying these encoding rules will be $C^d$ and $\epsilon$-robust for $\formula$. 
\begin{proof}[Proof of Theorem~\ref{thm:soundness}]
Let $(p_i^j)_{i \in \{0, \hdots, k\}, j \in \{1, \hdots, l\}}$ be control points picked according to the constraints presented in Section \ref{sec:encoding}. Immediate from Lemma~\ref{lemma:bezier_derivative} and equations (\ref{eq:dcontrolpoint},\ref{eq:c},\ref{eq:cd}), spline $\spline$ is $C^d$. 

The argument that $\spline$ is $\epsilon$-robust for $\formula$ follows similarly to \cite[Theorem 1]{sun_multi-agent_2022-1}. We present it here for completeness. Assuming $t_{l+1} \geq hrz(\formula)$, let $\signal$ be an arbitrary $C^d$ signal satisfying 
\begin{equation}
    \sup_{d' \in \{0, \hdots, d\},t \in [0, hrz(\formula)]} \left\|\diff[d']{\signal(t)}{t} - \diff[d']{\spline(t)}{t}\right\|_2 \leq \epsilon.
\end{equation}
The proof is by induction on the formula production rules. If $\formula \in \{\predicate, \neg \predicate, \dpredicate, \neg \dpredicate\}$ by Lemmas~\ref{lemma:ap}-\ref{lemma:negdap}, if $z_j^{\formula}$ is true then $(\signal, t) \vDash \formula$ for all $t \in [t_j, t_{j+1}]$.  

\begin{enumerate}
    \item [a.] If $\formula = \formula_1 \land \formula_2$, if $z_j^{\formula} = \top$ then both $z_j^{\formula_1} = z_j^{\formula_2} = \top$. As we assume the inductive hypothesis holds for $z_j^{\formula_1}$ and $z_j^{\formula_2}$, clearly it holds for $z_j^{\formula}$. 
    \item [b.] If $\formula = \formula_1 \lor \formula_2$, if $z_j^{\formula} = \top$ then either $z_j^{\formula_1} = \top$ or $z_j^{\formula_2} = \top$. By assumption the inductive hypothesis holds for both, implying it holds for $z_j^{\formula}$. 
\end{enumerate}
Now we consider the temporal operators. 
\begin{enumerate}
    \item[a.] Consider $\formula = \STLg{[a, b]}\formula_1$, assuming $z_j^{\formula} = \top$. Recall any spline segment $j'$ has duration $[t_{j'}, t_{j' + 1}]$. For any time $t' \in [t_j+a, t_j+b]$, semantics of the $\STLg{}$ operator require $(\signal, t') \vDash \formula_1$. The spline segments that overlap with that time interval are precisely the ones where $[t_{j'}, t_{j' + 1}] \cap  [t_j+a, t_j+b] \neq \emptyset$. By the encoding rules, this implies $z_{j'}^{\formula_1} = \top$. As the inductive hypothesis holds for $z_{j'}^{\formula_1}$ by assumption, it holds for $z_{j}^{\formula}$. 
    \item[b.] Consider $\formula = \STLf{[a, b]}\formula_1$, assuming $z_j^{\formula} = \top$.
    According to the encoding, $[t_{j+1} +a, t_j + b]$ is nonempty and there exists a segment $j'$ where $[t_{j'}, t_{j'+1}] \cap [t_{j+1} +a, t_j + b] \neq \emptyset$ and $z_{j'}^{\formula_1} = \top$. As the inductive hypothesis holds for $z_{j'}^{\formula_1}$, it implies for all $t' \in [t_{j'}, t_{j' + 1}]$, $(\signal, t') \vDash \formula_1$. For any $t \in [t_j, t_{j+1}]$ and $t' \in [t_{j'}, t_{j'+1}] \cap [t_{j+1} +a, t_j + b]$, we have $t + a \leq t' \leq t + b$, implying $(\signal, t) \vDash \STLf{[a, b]}\formula_1$. The inductive hypothesis holds for $z_j^{\formula}$. 
    \item[c.] Consider $\formula = \formula_1 \STLu{[a, b]} \formula_2$, assuming $z_j^{\formula} = \top$. By the same argument as the previous case, there exists some segment $j'$ (w.l.o.g. assume $j'$ is the first such segment) where for any $t \in [t_j, t_{j+1}]$ and $t' \in [t_{j'}, t_{j'+1}] \cap [t_{j+1} +a, t_j + b]$ we have $(\signal, t') \vDash \formula_2$. Now, for all $t'' \in [t, t']$ there exists a segment $j'' \leq j'$ where $t'' \in [t_{j''}, t_{j''+1}]$. As $t_j \leq t'' \leq t_{j+1}+b$, $[t_{j''}, t_{j''+1}] \cap [t_j, t_{j+1}+b] \neq \emptyset$ which implies $z_{j''}^{\formula_1} = \top$ by the encoding. By assumption the inductive hypothesis holds for $z_{j''}^{\formula_1}$, it follows for all $t'' \in [t, t'], (\signal, t'') \vDash \formula_1$. Since we previously established $(\signal, t') \vDash \formula_2$, we conclude the inductive hypothesis holds for $z_j^{\formula}$. 
    \item[d.] Consider $\formula = \formula_1 \STLr{[a, b]} \formula_2$, assuming $z_j^{\formula} = \top$. There exists a segment $j'$ where for any $t \in [t_j, t_{j+1}]$ and $t' \in [t + a, t+b]$ we have $t' \in [t_{j'}, t_{j' + 1}]$. It follows that $t' \in [t_j + a, t_{j + 1} + b]$, therefore $[t_{j'}, t_{j' + 1}] \cap [t_j + a, t_{j + 1} + b]$ is nonempty. 
    By the encoding, either $z_{j'}^{\formula_2} = \top$ or there exists segment $j'' < j$ where $[t_{j''}, t_{j'' + 1}] \cap [t_{j+1}, t_{j+1} + b] \neq \emptyset$ and $z_{j''}^{\formula_1} = \top$.
    As the inductive hypothesis holds by assumption for $z_{j'}^{\formula_2}$ and $z_{j''}^{\formula_1}$, in the first case clearly $(\signal, t') \vDash \formula_2$ so $(\signal, t) \vDash \formula_1 \STLr{[a, b]} \formula_2$ by the semantics of the $\STLr{}$ operator. 
    In the second case, pick any such $j''$ and $t'' \in [t_{j''}, t_{j''+1}] \cap [t_{j+1}, t_{j+1} + b]$. It follows that $t < t'' \leq t'$ and $(\signal, t'') \vDash \formula_1$ by the inductive hypothesis. By the semantics of the $\STLr{}$ operator, this implies $(\signal, t) \vDash \formula_1 \STLr{[a, b]} \formula_2$. 
\end{enumerate}
The inductive hypothesis holds for each production rule, we conclude for any STL formula $\formula$ and feasible spline $\spline$, if $z_1^{\formula} = \top$, any signal $\signal$ satisfying 
    $\sup\limits_{d' \in \{0, \hdots, d\},t \in [0, hrz(\formula)]} \left\|\diff[d']{\signal(t)}{t} - \diff[d']{\spline(t)}{t}\right\|_2 \leq \epsilon$
has $\signal \vDash \formula$.
\end{proof}

 



\end{document}

%% file: macros.tex
\DeclareMathOperator{\Time}{\mathcal{T}}
\DeclareMathOperator{\timeset}{\mathbb{T}}
\DeclareMathOperator{\signal}{\mathbf{x}}
\DeclareMathOperator{\domain}{\mathbb{R}^n}
\DeclareMathOperator{\predicate}{\mu}
\DeclareMathOperator{\dpredicate}{\mu^d}
\newcommand*\OR{\mid }

\usepackage[thinc]{esdiff}
\newcommand\curvederivative[1]{\diff{b(#1)}{t}}

\newcommand\curvederivativeargs[3]{
\diff[#3]{b^{#2}(#1)}{t}}
\DeclareMathOperator{\spline}{\mathcal{B}}
\newcommand{\Dcontrolpoint}[1]{p_i^{j(#1)}}
\newcommand{\Dcontrolpointi}[2]{p_{#2}^{j(#1)}}
\newcommand{\Dcontrolpointij}[3]{p_{#2}^{#3(#1)}}

\newcommand{\keydoor}{\textsc{key-door}}
\newcommand{\doorpuzzle}{\textsc{doorpuzzle}}
\newcommand{\tasks}{\textsc{tasks}}
\newcommand{\quadgoals}{\textsc{quadgoals}}
\newcommand{\quadmaze}{\textsc{quadmaze}}

\DeclareMathOperator{\tdelta}{\Delta t}

\DeclareMathOperator*{\argmax}{argmax}

\DeclareMathOperator{\poly}{\textsc{poly}}

\DeclareMathOperator{\formula}{\varphi}
\newcommand{\STLu}[1]{\mathbf{U}_{#1}}
\newcommand{\STLr}[1]{\mathbf{R}_{#1}}
\newcommand{\STLf}[1]{\mathbf{F}_{#1}}
\newcommand{\STLg}[1]{\mathbf{G}_{#1}}

\newcommand{\quadframe}{\mathfrak{B}}
\newcommand{\inertialframe}{\mathfrak{I}}
\newcommand{\quadx}{x}

\newcommand{\quadv}{v}
\newcommand{\quadR}{R}
\newcommand{\quadw}{\omega}
\newcommand{\quadyaw}{\theta}
\newcommand{\quadforce}{f}
\newcommand{\quadinertia}{J}
\newcommand{\SOthree}{\mathrm{SO}(3)}